\documentclass[11pt]{article}
\usepackage[a4paper,left=2.2cm,right=2.2cm,top=2.5cm,bottom=2.5cm]{geometry}
\usepackage{indentfirst}
\usepackage[numbers]{natbib}
\usepackage{amsmath,amssymb,bm,mathrsfs,slashed}
\usepackage{graphicx,array,booktabs}
\usepackage[export]{adjustbox}
\usepackage[colorlinks=true,linkcolor=blue,citecolor=blue,urlcolor=blue]{hyperref}
\usepackage[normalem]{ulem}
\usepackage{xcolor}

\newcommand{\diag}{\operatorname{diag}}
\newcommand{\Lag}{\mathcal{L}}

\newcommand{\etais}{\mathring{\overline{\eta}}}
\newcommand{\etapis}{\mathring{\overline{\eta}}^{\prime}}
\newcommand{\ct}{c_{\theta}}
\newcommand{\st}{s_{\theta}}
\newcommand{\rQ}{r_Q}

\newcommand{\chpt}{$\chi$PT}

\newcommand{\email}[1]{\footnote{{\em } \texttt{#1}}}

\begin{document}
	
\title{\bf ALP-Meson Mixing and Diphoton Couplings from ALP-Gluon and ALP-Quark Interactions}
\author{\small Jin Hao,\, Jin-Bao Wang\email{wangjinbao@hebtu.edu.cn},\, Zhi-Hui Guo\email{zhguo@hebtu.edu.cn}\\[0.5em]
{ \small\it Department of Physics and Hebei Key Laboratory of Photophysics Research and Application, } \\ 
{\small\it Hebei Normal University,  Shijiazhuang 050024, China} \\ [0.3em]
}
\date{}
	
\maketitle

\begin{abstract}
The diphoton decay provides an important probe of axion-like particles (ALPs), whose two-photon couplings receive important hadronic contributions from mixing with the neutral pseudoscalar mesons $\pi^0$, $\eta$, and $\eta'$. In this work, retaining the ALP bare mass and allowing for the ALP-gluon and flavor-diagonal ALP derivative couplings to light-quark axial currents, we revisit ALP–$\pi^0$–$\eta$–$\eta'$ mixing in $U(3)$ chiral perturbation theory and compute the ALP mass shift and the two-photon amplitudes of all the four states up to next-to-leading order, including terms linear in strong isospin breaking. We explicitly verify that the ALP mass correction and the full $a\to\gamma\gamma$ amplitude are independent of the choice of axial quark-field rotation. In the QCD-axion limit, the contributions from the axion-quark couplings vanish up to $\mathcal{O}(1/f_a^2)$ in the axion mass squared and up to $\mathcal{O}(1/f_a)$ in the two-photon coupling, with $f_a$ the axion decay constant. The axion diphoton coupling from the model-independent axion-gluon interaction perfectly agrees with recent lattice QCD determinations. In the ALP case, different ALP-quark couplings yield similar mass corrections and two-photon couplings at low ALP masses. At higher masses, both quantities become more sensitive to the ALP-quark couplings, whose contributions to the two-photon amplitude can become comparable to those induced by the ALP-gluon interaction.
\end{abstract}

\section{Introduction}

The appearance of the $\theta$ term in QCD and its experimental upper limit $\bar{\theta}\lesssim 10^{-10}$ constitute the so-called strong CP problem. To understand this problem, Peccei and Quinn (PQ) introduced a global  symmetry~\cite{Peccei:1977hh,Peccei:1977ur}, denoted by $U(1)_{\rm PQ}$, and the spontaneous breaking of this symmetry gives rise to the QCD axion~\cite{Weinberg:1977ma,Wilczek:1977pj}. The PQ symmetry is explicitly broken by the QCD $U(1)_A$ anomaly, leading to the nonvanishing axion mass $m_a$ that is completely determined by nonperturbative QCD dynamics through $m_a^2 = \frac{m_um_d}{(m_u+m_d)^2}\frac{F_{\pi}^2}{f_a^2}m_\pi^2$, up to an undetermined scale parameter $f_a$, referred to as the axion decay constant. 
Axion-like particle (ALP)~\cite{Agrawal:2017ksf,Bauer:2020jbp,Foster:2022ajl} corresponds to a more general extension of the QCD axion. It can have other sources of mass in addition to the anomaly, making its mass and decay constant independent parameters. In the following, we denote both the QCD axion and the ALP by $a$, distinguishing the two by their mass terms.

The decay $a\to\gamma\gamma$ provides a clean experimental signature for light ALPs. For example, Belle~II seeks for ALPs produced in $e^+e^-\to\gamma a$~\cite{BelleII:2020ALP,BelleII:2026ALP}, and BESIII searches for ALPs in radiative $J/\psi\to\gamma a$ decays~\cite{BESIII:2024ALP}. Both experiments look for a narrow peak in the two-photon invariant-mass spectrum of three-photon events. NA62 has also sought the promptly decaying ALPs from the $K^+\to\pi^+a$ process, using the $K^+\to\pi^+\gamma\gamma$ sample to probe the ALP properties~\cite{NA62:2023olg}. For ALP masses below the chiral symmetry breaking scale, the $a\to\gamma\gamma$ decay can be reliably calculated in the framework of chiral perturbation theory (\chpt)~\cite{Gasser:1983yg,Gasser:1984gg}. Its decay amplitude receives contributions both from the local $a\gamma\gamma$ vertex and from the mixing between the ALP and the neutral pseudoscalar mesons $\pi^0,\eta,$ and $\eta'$, which can also decay into $\gamma\gamma$ through the triangle anomaly~\cite{Wess:1971yu,Witten:1983tw}. It has been shown in Refs.~\cite{Bauer:2021wjo,Wang:2026ifg} that a redefinition of the quark fields can alter the individual contributions, while only the sum of all contributions at a given order is invariant under the field redefinition and thus physical. The independence of physical amplitudes from such quark field redefinitions provides a nontrivial check on the calculations, while one should be cautious when only including the ALP--meson mixing terms for processes involving ALPs~\cite{Bhattacharya:2021shk,Notari:2022ffe,Lu:2026ywc}.

In the QCD axion case, the axion mass and the axion-diphoton coupling $g_{a\gamma\gamma}$ have been studied up to next-to-leading order (NLO) in $SU(2)$~\cite{GrillidiCortona:2015jxo} and $SU(3)$~\cite{Lu:2020rhp} \chpt. For the ALP case, Ref.~\cite{Bauer:2020jbp} presented the $a\to\gamma\gamma$ decay width at leading order (LO). Recently, the study of the axion mass and axion two-photon couplings has been further pursued in $U(3)$ \chpt~\cite{Gao:2022xqz,Gao:2025ib},  where the singlet $\eta_0$ is explicitly introduced as the ninth pseudo-Nambu-Goldstone boson (pNGB) guided by the large-$N_C$ QCD argument~\cite{Herrera-Siklody:1996tqr,Kaiser:2000gs}. Within the $U(3)$ chiral framework, Ref.~\cite{Gao:2022xqz} analyzed the mixing between the ALP and the $\pi^0$, $\eta$, and $\eta'$ mesons, as well as their diphoton decays, up to NLO by focusing on the model-independent $aG\widetilde{G}$ interaction. Ref.~\cite{Gao:2025ib} further included the important first-order isospin-breaking (IB) correction from $m_u\neq m_d$. A recent lattice QCD calculation~\cite{Lin:2026hbw} of the axion-diphoton coupling near the physical pion mass confirms the previous result in the isospin limit~\cite{Gao:2022xqz} and also the IB correction~\cite{Gao:2025ib} after correcting the estimate of the IB parameter $\epsilon=B(m_u-m_d)$.

In this work, we extend the previous $U(3)$ $\chi$PT  studies of Refs.~\cite{Gao:2022xqz,Gao:2025ib} by  including the ALP-quark interactions, such as the derivative ALP coupling to the axial-vector quark current, rather than restricting attention to the ALP-gluon contribution considered there. The ALP--meson mixing, the ALP mass, and its diphoton coupling will be computed up to NLO in $U(3)$ \chpt. This allows us to simultaneously investigate the roles of ALP-quark and ALP-gluon couplings in these quantities. We keep the parameter of the quark-field redefinition arbitrary throughout the calculation and explicitly verify that the ALP mass correction and the ALP-diphoton coupling are independent of it. These results, based on the general ALP interactions, provide useful references for ALP searches and for further estimates of processes involving ALPs. 

This paper is organized as follows. Sec.~\ref{sec:framework} introduces the quark/gluon-level ALP effective Lagrangian and its matching onto $U(3)$ \chpt. Sec.~\ref{sec:mixing-mass} gives the field redefinitions from the original flavor eigenstates to the mass eigenstates and the ALP mass correction up to NLO, including linear strong isospin breaking terms. In Sec.~\ref{sec:diphoton}, we calculate the form factors for $\phi\to\gamma\gamma$ with $\phi=\pi^0,\eta,\eta',a$. Sec.~\ref{sec:phenomenology} determines the relevant NLO Wess--Zumino--Witten (WZW) couplings from the measured neutral-meson diphoton rates, presents numerical results for the QCD-axion mass and diphoton coupling, and studies the ALP-mass dependence of the diphoton coupling and mass correction for the Kim--Shifman--Vainshtein--Zakharov (KSVZ)-like and Dine--Fischler--Srednicki--Zhitnitsky (DFSZ)-like benchmark interactions. Finally, Sec.~\ref{sec:summary} gives a brief summary and conclusions.

\section{Effective Lagrangians}
\label{sec:framework}

\subsection{Effective ALP Lagrangian at quark/gluon level}

Below the chiral symmetry breaking scale of QCD, the relevant ALP interactions are those with the light quarks, photons, and gluons. Up to $\mathcal{O}(1/f_a)$, the quark/gluon-level ALP Lagrangian reads~\cite{GrillidiCortona:2015jxo,DiLuzio:2020wdo}
\begin{equation}
\begin{aligned}
\Lag_{\text{ALP}}=&\frac12\partial_\mu a\partial^\mu a-\frac12 m_{a,0}^2a^2+\frac{a}{f_a}\frac{\alpha_s}{8\pi}G^A_{\mu\nu}\tilde G^{A,\mu\nu}+\frac14c_{a\gamma\gamma}^0aF_{\mu\nu}\tilde F^{\mu\nu}\\&+\bar q\,i\slashed D q
-\bar q_RM_qq_L-\bar q_LM_qq_R+\frac{\partial_\mu a}{2f_a}  \bar q\gamma^\mu \gamma_5c_{q}^0 q\,.
\end{aligned}
\label{eq:before-aixon}
\end{equation}
Here $q=(u,d,s)^T$ collects the three light-quark fields, and $M_q=\diag(m_u,m_d,m_s)$ is their mass matrix. We denote the electromagnetic and gluon field strengths by $F_{\mu\nu}$ and $G^A_{\mu\nu}$, with $A$ the color index. Their duals are $\tilde F^{\mu\nu}=\frac12\varepsilon^{\mu\nu\rho\sigma}F_{\rho\sigma}$ and $\tilde G^{A,\mu\nu}=\frac12\varepsilon^{\mu\nu\rho\sigma}G^A_{\rho\sigma}$, with $\varepsilon_{0123}=+1$. 
The first two terms in Eq.~\eqref{eq:before-aixon} give the free ALP Lagrangian, with $m_{a,0}$ an independent bare mass. In the QCD-axion limit $m_{a,0}=0$, the axion-gluon term $aG\tilde G$ is required by the Peccei--Quinn mechanism to address the strong CP issue and is therefore considered as the model-independent axion interaction.  The coefficient of the local ALP-photon interaction is given by $c_{a\gamma\gamma}^0=\frac{\alpha_{\rm em}}{2\pi f_a}\frac EN$, where $\alpha_{\rm em}=e^2/(4\pi)$ and $E/N$ is the ratio of the electromagnetic and color anomaly coefficients. The diagonal matrix $c_q^0=\diag(c_u^0,c_d^0,c_s^0)$ contains the ALP couplings to the individual light-quark axial currents. These couplings depend on the underlying axion model. In the KSVZ scenario~\cite{Kim:1979if,Shifman:1979if}, they are given by
\begin{equation}
\begin{aligned}
c_u^0=c_d^0=c_s^0=0\,.
\end{aligned}
\label{eq:ksvz-quark-couplings}
\end{equation}
The corresponding couplings in the DFSZ model~\cite{Zhitnitsky:1980tq,Dine:1981rt} read
\begin{equation}
\begin{aligned}
c_u^0=\frac13\cos^2\beta,
\qquad
c_d^0=c_s^0=\frac13\sin^2\beta\,,
\end{aligned}
\label{eq:dfsz-quark-couplings}
\end{equation}
where $\tan\beta=v_u/v_d$ is the ratio of the vacuum expectation values of the two Higgs doublets. We use the same couplings to define the KSVZ-like and DFSZ-like ALP benchmarks with $m_{a,0}\neq0$.

To track how the anomalous ALP-gluon interaction enters the chiral theory, one can perform an ALP-dependent axial rotation of the light-quark fields~\cite{GrillidiCortona:2015jxo,Wang:2026ifg},
\begin{equation}
\begin{aligned}
q\longrightarrow
\exp\left(\frac{ia}{2f_a}\gamma_5\kappa_q\right)q\,,
\end{aligned}
\label{eq:rotation}
\end{equation}
where $\kappa_q=\diag(\kappa_u,\kappa_d,\kappa_s)$ denotes an arbitrary real diagonal matrix in the light-quark flavor space. The rotation induces a phase in the quark mass matrix and shifts the derivative coupling through the quark kinetic term. It also modifies the coefficients of the ALP-gluon and ALP-photon operators through the corresponding anomalies. Including these changes, one can obtain
\begin{equation}
\begin{aligned}
\Lag_{\text{ALP}}^{\kappa_q}=&
\frac12\partial_\mu a\partial^\mu a
-\frac12m_{a,0}^2a^2
+r_Q\frac{a}{f_a}\frac{\alpha_s}{8\pi}
G^A_{\mu\nu}\widetilde G^{A,\mu\nu}
+\frac14c_{a\gamma\gamma}aF_{\mu\nu}\widetilde F^{\mu\nu}
\\
&+\bar q\,i\slashed D q
-\bar q_RM_aq_L-\bar q_LM_a^\dagger q_R
+\frac{\partial_\mu a}{2f_a}
\bar q\gamma^\mu\gamma_5c_q q\,,
\end{aligned}
\label{eq:after-aixon}
\end{equation}
where
\begin{equation}
\begin{aligned}
c_q&=c_q^0-\kappa_q,\qquad r_Q=1-\operatorname{Tr}(\kappa_q),\qquad M_a=M_qe^{-ia\kappa_q/f_a},\\c_{a\gamma\gamma}&=c_{a\gamma\gamma}^0-N_C\frac{\alpha_{\rm em}}{\pi f_a}\operatorname{Tr}(\kappa_qQ^2),\qquad Q=\operatorname{diag}\left(\frac23,-\frac13,-\frac13\right)\,.
\end{aligned}
\label{eq:rotated-sources}
\end{equation}
The choice $\operatorname{Tr}(\kappa_q)=1$ removes the explicit $aG\widetilde G$ interaction~\cite{Georgi:1986df,GrillidiCortona:2015jxo}.
In this work, instead of imposing a specific realization of $\kappa_q$, we will retain its general form throughout, so that the independence of the physical results from the quark field redefinition in Eq.~\eqref{eq:rotation} can be checked explicitly. The quadratic terms needed for the mass calculation follow from the expansion of the rotated quark mass matrix,
\begin{equation}
\begin{aligned}
M_a=M_q-\frac{ia}{f_a}M_q\kappa_q-\frac{a^2}{2f_a^2}M_q\kappa_q^2+\mathcal O\left(\frac{a^3}{f_a^3}\right)\,.
\end{aligned}
\label{eq:rotated-mass-expansion}
\end{equation}
The term of order $a^2/f_a^2$ contributes to the ALP mass at the order considered here. Using the charge matrix $Q$ in Eq.~\eqref{eq:rotated-sources}, we can write the rotated local diphoton coupling as
\begin{equation}
\begin{aligned}
c_{a\gamma\gamma}
&=\frac{\alpha_{\rm em}}{2\pi f_a}
\left[
\frac EN-\frac23(4\kappa_u+\kappa_d+\kappa_s)
\right]\,.
\end{aligned}
\label{eq:local-photon-coupling}
\end{equation}
Varying $\kappa_q$ redistributes the contributions between the direct ALP-photon coupling and ALP--meson mixing. Since the physical diphoton amplitude is invariant under the quark-field redefinition, the $\kappa_q$ dependence of these contributions must cancel in their sum. The ALP mass correction must likewise be independent of $\kappa_q$. The independence of both observables from $\kappa_q$ provides a nontrivial check of the correctness of the calculations. 

\subsection{$U(3)$ chiral Lagrangian and anomalous WZW interactions}

In the three-flavor chiral limit, the spontaneous breaking of $SU(3)_L\times SU(3)_R$ to $SU(3)_V$ gives rise to the Goldstone octet $\pi$, $K$, and $\eta_8$ of $SU(3)$ $\chi$PT~\cite{Gasser:1984gg}. The QCD $U(1)_A$ anomaly gives the flavor singlet $\eta_0$ a mass $M_0$ even for vanishing quark masses. Since $M_0^2$ is suppressed by $1/N_C$, the $\eta_0$ becomes the ninth Goldstone boson in the combined chiral and large-$N_C$ limits~\cite{Witten:1979vv,Veneziano:1979ec}. We can therefore combine the octet and singlet into a nonet in $U(3)$ $\chi$PT, represented by
\begin{equation}
\begin{aligned}
\Phi&=\begin{pmatrix}
\frac{\pi^0}{\sqrt2}+\frac{\eta_8}{\sqrt6}+\frac{\eta_0}{\sqrt3}&\pi^+&K^+\\
\pi^-&-\frac{\pi^0}{\sqrt2}+\frac{\eta_8}{\sqrt6}+\frac{\eta_0}{\sqrt3}&K^0\\
K^-&\bar K^0&-\frac{2\eta_8}{\sqrt6}+\frac{\eta_0}{\sqrt3}
\end{pmatrix}\,.
\end{aligned}
\label{eq:Uconvention}
\end{equation}

The $U(3)$ theory is organized as a simultaneous expansion in momenta, light-quark masses, and $1/N_C$, with $\mathcal O(\delta)\sim\mathcal O(p^2)\sim\mathcal O(m_q)\sim\mathcal O(1/N_C)$~\cite{Kaiser:2000gs}. In this $\delta$ counting, the LO chiral Lagrangian in the presence of the ALP is given by~\cite{Gao:2022xqz}
\begin{equation}
\begin{aligned}
\Lag^{\rm LO}_{U(3)\text{-ALP}}={}&\frac12\partial_\mu a\partial^\mu a-\frac12m_{a,0}^2a^2+\frac{F^2}{4}\langle u_\mu u^\mu+\chi_+\rangle+\frac{F^2M_0^2}{12}X^2\,.
\end{aligned}
\label{eq.laglo}
\end{equation}
The building blocks and external sources entering this Lagrangian read
\begin{equation}
\begin{aligned}
&u=e^{i\frac{\Phi}{\sqrt2 F}},\qquad  r_\mu=\frac{\partial_\mu a}{2f_a}c_q-eQ A_\mu,\qquad \ell_\mu=-\frac{\partial_\mu a}{2f_a}c_q-eQ A_\mu,\\&u_\mu=i\big\{u^\dagger(\partial_\mu-i r_\mu)u- u(\partial_\mu-i \ell_\mu)u^\dagger\big\},  \\  &\chi_a=2BM_a ,\qquad \chi_\pm=u^\dagger\chi_au^\dagger\pm u\chi_a^\dagger u,  \\ & X=2\log\det u+i\theta=i\big(\frac{\sqrt6\eta_0}{F}-\rQ\frac{a}{f_a}\big)\,,\quad \theta=-\rQ\frac{a}{f_a}\,.
\end{aligned}
\end{equation}
The brackets $\langle\cdots\rangle$ denote the trace over light-quark flavors. The $c_q$ terms in the right- and left-handed sources $r_\mu$ and $\ell_\mu$ enter the ALP--meson mixing. The residual ALP-gluon interaction in Eq.~\eqref{eq:after-aixon} is incorporated through the topological source $\theta=-\rQ a/f_a$, which enters the singlet combination $X=i\big(\frac{\sqrt6\eta_0}{F}+\theta\big)$. We express the quark masses $m_u,m_d$ and $m_s$ in terms of the LO pion mass squared, the averaged kaon mass squared at LO and the IB parameter $\epsilon$ as 
\begin{equation}
m_{\overline\pi}^2=B(m_u+m_d)\,, \quad m_{\overline K}^2=B\left(m_s+\frac{m_u+m_d}{2}\right)\,, \quad \epsilon=B(m_u-m_d)\,.
\end{equation}
This convention is consistent with that of Ref.~\cite{Gao:2022xqz} but differs from that of Ref.~\cite{Gao:2025ib}, where the LO neutral kaon mass is adopted.   

At NLO, four operators contribute to the mixing of the ALP with the neutral mesons and their masses,
\begin{equation}
\begin{aligned}
\Lag^{\rm NLO}_{U(3)\text{-ALP}}=L_5\langle u^\mu u_\mu\chi_+\rangle
+\frac{L_8}{2}\langle\chi_+\chi_++\chi_-\chi_-\rangle-\frac{F^2\Lambda_1}{12}\partial^\mu X \partial_\mu X
-\frac{F^2\Lambda_2}{12}X\langle\chi_-\rangle\,.
\end{aligned}
\label{eq.lagnlo}
\end{equation}
The terms proportional to $L_5$ and $L_8$ in Eq.~\eqref{eq.lagnlo} share the same forms of the counterparts of the NLO $SU(3)$ operators, while those proportional to $\Lambda_1$ and $\Lambda_2$ arise in the $U(3)$ theory. The former have $L_5,L_8\sim\mathcal O(N_C)$ and contribute at $\mathcal O(p^4N_C)$. The latter have $\Lambda_1,\Lambda_2\sim\mathcal O(1/N_C)$ and contribute at $\mathcal O(p^2N_C^0)$. In the NLO Lagrangian, the $L_5$ and $\Lambda_1$ terms contribute to the kinetic mixing through $u_\mu u^\mu$ and $\partial_\mu X\partial^\mu X$, respectively. The $L_8$ and $\Lambda_2$ terms give rise to the mass mixing. For the numerical analysis, we take the low-energy constants (LECs) and their uncertainties in Ref.~\cite{Gao:2022xqz}, which are obtained from the fits to lattice $\pi$, $K$, $\eta$, and $\eta'$ data.  

The anomalous WZW Lagrangian supplies the meson-photon-photon and ALP-photon-photon vertices entering the ALP diphoton decay amplitudes. At LO, it generates the meson-photon-photon vertices that contribute to the $a\to\gamma\gamma$ amplitude through ALP--meson mixing. The relevant term reads~\cite{Wess:1971yu,Witten:1983tw}
\begin{equation}
\begin{aligned}
\Lag_{WZW}^{\rm LO}=-\frac{3\sqrt2e^2}{8\pi^2F}
\varepsilon_{\mu\nu\rho\sigma}\partial^\mu A^\nu\partial^\rho A^\sigma
\langle Q^2\Phi\rangle\,.
\end{aligned}
\label{eq.lagwzwlo}
\end{equation}
At NLO, there are two relevant operators~\cite{Moussallam:1994xp}
\begin{equation}
\begin{aligned}
\Lag_{WZW}^{\rm NLO}={}&it_1\varepsilon_{\mu\nu\rho\sigma}
\langle f_+^{\mu\nu}f_+^{\rho\sigma}\chi_-\rangle
-i k_3\varepsilon_{\mu\nu\rho\sigma}
\langle f_+^{\mu\nu}f_+^{\rho\sigma}\rangle X\,,
\end{aligned}
\label{eq.lagwzwnlo}
\end{equation}
where
\begin{equation}
\begin{gathered}
f_+^{\mu\nu}= uF_L^{\mu\nu}u^\dagger + u^\dagger F_R^{\mu\nu}u,\\F_L^{\mu\nu}= \partial^\mu\ell^\nu - \partial^\nu\ell^\mu - i[\ell^\mu,\ell^\nu],\qquad F_R^{\mu\nu}= \partial^\mu r^\nu - \partial^\nu r^\mu - i[r^\mu,r^\nu]\,.
\end{gathered}
\end{equation}
Additionally, the local interaction $\frac{1}{4}c_{a\gamma\gamma}aF_{\mu\nu}\tilde F^{\mu\nu}$ gives the direct $a\gamma\gamma$ vertex. Substituting $F_{\mu\nu}=\partial_\mu A_\nu-\partial_\nu A_\mu$ and using the antisymmetry property of the Levi-Civita tensor, it can be expressed in the same tensor structure as the WZW terms in Eqs.~\eqref{eq.lagwzwlo} and \eqref{eq.lagwzwnlo}
\begin{equation}
\begin{aligned}
\Lag_{a\gamma\gamma}^{\rm dir}
&=\frac14c_{a\gamma\gamma}\,aF_{\mu\nu}\tilde F^{\mu\nu}
=\frac{c_{a\gamma\gamma}}{2}\,a\,
\varepsilon_{\mu\nu\rho\sigma}
\partial^\mu A^\nu\partial^\rho A^\sigma\,.
\end{aligned}
\label{eq:direct-lagrangian}
\end{equation}
It should be emphasized that the ALP dependent fields $\chi_-$ and $X$ in Eq.~\eqref{eq.lagwzwnlo} also give rise to direct $a\gamma\gamma$ vertices.
By combining the direct and meson vertices in Eqs.~\eqref{eq.lagwzwlo}-\eqref{eq:direct-lagrangian} to calculate the ALP diphoton decay amplitude, one needs to perform the field redefinitions to remove the mixing of the ALP and neutral mesons $\pi^0,\eta$ and $\eta'$.  These field redefinitions are derived in the following and then used to check the cancellation of the $\kappa_q$ dependence in the full amplitude.

\section{ALP--meson mixing and the ALP mass up to NLO}
\label{sec:mixing-mass}

The ALP and the neutral mesons mix through the quadratic terms of the chiral Lagrangians in Eqs.~\eqref{eq.laglo} and \eqref{eq.lagnlo}. Starting from the fields $\phi_0=(\pi^0,\eta_8,\eta_0,a)^T$, we first bring the kinetic terms to the canonical forms and then diagonalize the mass matrix order by order in the $\delta$ expansion. The resulting field redefinitions also determine how the meson vertices contribute to the physical $a\to\gamma\gamma$ amplitude.

\subsection{Leading-order mixing}

Apart from the $\delta$ expansion, the IB parameter $\epsilon$ and the inverse decay constant $1/f_a$ are treated as independent expansion parameters. At both LO and NLO in the $\delta$ expansions, we keep the linear $\epsilon$ corrections. The ALP--meson mixing is retained up to $\mathcal{O}(1/f_a)$ and the diagonal ALP terms up to $\mathcal{O}(1/f_a^2)$. The quadratic part of Eq.~\eqref{eq.laglo} then gives 
\begin{equation}
\begin{aligned}
\mathcal{L}_{\rm LO}^{\rm bilinear}&=\frac{1+\mathcal K_{aa}}{2}\partial_\mu a\,\partial^\mu a+\frac{1}{2}\partial_\mu\pi^{0}\,\partial^\mu\pi^{0}+\frac{1}{2}\partial_\mu\eta_{8}\,\partial^\mu\eta_{8} +\frac{1}{2}\partial_\mu\eta_{0}\,\partial^\mu\eta_{0}
\\&+\mathcal K_{\pi^{0}a}\partial^\mu\pi^{0}\partial_\mu a+\mathcal K_{\eta_{8}a}\partial^\mu\eta_{8}\partial_\mu a+\mathcal K_{\eta_{0}a}\partial^\mu\eta_{0}\partial_\mu a
\\& -\frac{\mathcal M_{aa}}{2} a a-\frac{\mathcal M_{{\pi}^{0}{\pi}^{0}}}{2}\pi^{0}\pi^{0}-\frac{\mathcal M_{{\eta}_{8}{\eta}_{8}}}{2}\eta_{8}\eta_{8}-\frac{\mathcal M_{{\eta}_{0}{\eta}_{0}}}{2}\eta_{0}\eta_{0}-\mathcal M_{{\eta}_{8}{\eta}_{0}}\eta_{8}\eta_{0}\\
&
-\mathcal M_{{\pi}^{0}{\eta}_{8}}\pi^{0}\eta_{8}-\mathcal M_{{\pi}^{0}{\eta}_{0}}\pi^{0}\eta_{0}-\mathcal M_{{\pi}^{0}a}\pi^{0}a-\mathcal M_{{\eta}_{8}a}\eta_{8}a-\mathcal M_{{\eta}_{0}a}\eta_{0}a\,.
\end{aligned}
\end{equation}
Collecting the kinetic and mass terms of the $\phi_0=(\pi^0,\eta_8,\eta_0,a)^T$ fields into matrices, we write
\begin{equation}
\begin{aligned}
 \Lag^{\rm bilinear}_{\rm LO}
 =\frac12\partial_\mu\phi_0^T \mathcal K_{\rm  LO}\partial^\mu\phi_0
  -\frac12\phi_0^T\mathcal M_{\rm  LO}\phi_0\,,
\end{aligned}
\label{eq:bilinear}
\end{equation}
where the LO kinetic and mass matrices have the block forms
\begin{equation}
\begin{aligned}
\mathcal K_{\rm  LO}=\begin{pmatrix}\mathbf1_{3\times 3}&\bm K_{3\times 1}\\ \bm K_{3\times 1}^T&1+\mathcal K_{aa}\end{pmatrix},\qquad \mathcal M_{\rm  LO}=
 \begin{pmatrix}\bm M_{3\times 3}&\bm M_{3\times 1}\\ \bm M_{3\times 1}^T&\mathcal M_{aa}\end{pmatrix}\,.
\end{aligned}
\label{eq:Kmatrix}
\end{equation}
The matrix elements of $\mathcal K_{\rm LO}$ involving ALP are 
\begin{equation}
\begin{aligned}
 \bm K_{3\times 1}= \begin{pmatrix}
 \mathcal K_{\pi^{0}a}\\
 \mathcal K_{\eta_{8}a}\\
 \mathcal K_{\eta_{0}a}
 \end{pmatrix}=-\frac F{2f_a}
 \begin{pmatrix}
 c_u-c_d\\
 \frac{c_u+c_d-2c_s}{\sqrt3}\\
 \sqrt{\frac23}(c_u+c_d+c_s)
 \end{pmatrix}, \qquad \mathcal K_{aa}=\frac{F^2}{2f_a^2}
 (c_u^2+c_d^2+c_s^2)\,.
\end{aligned}
\label{eq:deltaK}
\end{equation}
The meson block of $\mathcal M_{\rm LO}$ has the following matrix elements
\begin{equation}
\begin{aligned}
\bm  M_{3\times 3}&=\begin{pmatrix}
 \mathcal M_{\pi^{0}\pi^{0}}&\mathcal M_{\pi^{0}\eta_{8}}&\mathcal M_{\pi^{0}\eta_{0}}\\
 \mathcal M_{\pi^{0}\eta_{8}}&\mathcal M_{\eta_{8}\eta_{8}}&
 \mathcal M_{\eta_{8}\eta_{0}}\\
 \mathcal M_{\pi^{0}\eta_{0}}&\mathcal M_{\eta_{8}\eta_{0}}&
 \mathcal M_{\eta_{0}\eta_{0}}
 \end{pmatrix}\\&=\begin{pmatrix}
 B(m_u+m_d)&\frac{B(m_u-m_d)}{\sqrt3}&\sqrt{\frac23}B(m_u-m_d)\\
 \frac{B(m_u-m_d)}{\sqrt3}&\frac B3(m_u+m_d+4m_s)&
 \frac{\sqrt2 B}{3}(m_u+m_d-2m_s)\\
 \sqrt{\frac23}B(m_u-m_d)&\frac{\sqrt2 B}{3}(m_u+m_d-2m_s)&
 M_0^2+\frac{2B}{3}(m_u+m_d+m_s)
 \end{pmatrix}\,.
\end{aligned}
\end{equation}
The mass matrix elements involving ALP are
\begin{equation}
\begin{aligned}
\bm M_{3\times 1}&=\begin{pmatrix}
 \mathcal M_{\pi^{0}a}\\
 \mathcal M_{\eta_{8}a}\\
 \mathcal M_{\eta_{0}a}
 \end{pmatrix}=\frac{F}{f_a}\begin{pmatrix}
 B(m_u\kappa_u-m_d\kappa_d)\\
 \frac{B}{\sqrt3}(m_u\kappa_u+m_d\kappa_d-2m_s\kappa_s)\\
 \frac{1}{\sqrt6}
 \left[2B(m_u\kappa_u+m_d\kappa_d+m_s\kappa_s)-M_0^2\rQ\right]
 \end{pmatrix},\\[0.5em] \mathcal M_{aa}&=m_{a,0}^2
 +\frac{F^2M_0^2}{6f_a^2}\rQ^2
 +\frac{BF^2}{f_a^2}(m_u\kappa_u^2+m_d\kappa_d^2+m_s\kappa_s^2)\,.
\end{aligned}
\label{eq:aabare}
\end{equation}

Next, we bring the kinetic terms of the $\phi_0$ fields to their canonical forms to the accuracy specified above, and use the new symbol $\tilde\phi$ for the canonical states  
\begin{equation}
\begin{aligned}
\tilde\phi=(\tilde \pi^0,\tilde\eta_8,\tilde\eta_0,\tilde a)^T=A\phi_0\,,\qquad
A=\begin{pmatrix}
\mathbf{1}_{3\times 3} & -\bm a_{3\times 1}\\
-\bm a_{3\times 1}^T & 1-a_{44}
\end{pmatrix}\,,
\end{aligned}
\label{eq:Ainverse}
\end{equation}
where
\begin{equation}
\begin{aligned}
\bm a_{3\times 1}
=\frac{F}{f_a}
\begin{pmatrix}
\frac{1}{4}(c_u-c_d)\\
\frac{1}{4\sqrt{3}}(c_u+c_d-2c_s)\\
\frac{1}{2\sqrt{6}}(c_u+c_d+c_s)
\end{pmatrix},
\qquad
a_{44}=-\frac{3F^2}{16f_a^2}(c_u^2+c_d^2+c_s^2)\,.
\end{aligned}
\label{eq:aij}
\end{equation}
This transformation gives $(A^T)^{-1}\mathcal K_{\rm LO}A^{-1}=\mathbf1_{4\times4}$ and replaces the mass matrix by $(A^T)^{-1}\mathcal M_{\rm LO}A^{-1}$. The mass matrix is then diagonalized in two steps. Following the earlier works~\cite{Gao:2022xqz,Gao:2025ib}, we first remove the $\tilde\eta_8$--$\tilde\eta_0$ mixing in the isospin limit by a rotation through the angle $\theta$, 
\begin{equation}
\begin{aligned}
 \begin{pmatrix}\etais\\\etais^{\prime}\end{pmatrix}
 =\begin{pmatrix}
 \ct&-\st\\\st&\ct
 \end{pmatrix}
 \begin{pmatrix}\tilde\eta_8\\\tilde\eta_0 \end{pmatrix}\,,\quad \st&=-\left(
 1+\frac{\left(3M_0^2-2\Delta^2+
 \sqrt{9M_0^4-12M_0^2\Delta^2+36\Delta^4}\right)^2}
 {32\Delta^4}\right)^{-\frac12}\,,
\end{aligned}
\label{eq:R}
\end{equation}
with $\Delta^2=m_{\overline K}^2-m_{\overline\pi}^2$. 
The squared masses associated with $\etais$ and $\etapis$ take the form 
\begin{equation}\label{eq:metaLO}
\begin{aligned}
m_{\overline \eta}^2=&\frac{M_0^2}{2}+m_{\overline K}^2
 -\frac12\sqrt{M_0^4-\frac43M_0^2\Delta^2+4\Delta^4}\,,\\
m_{\overline \eta'}^2=&\frac{M_0^2}{2}+m_{\overline K}^2
 +\frac12\sqrt{M_0^4-\frac43M_0^2\Delta^2+4\Delta^4}\,.
\end{aligned}
\end{equation}
We then treat the remaining $\tilde\pi^0$--$\etais$--$\etapis$ and ALP mixings perturbatively. The mass eigenstates at LO are obtained through the rotation $V$, which is defined by 
\begin{equation}
\begin{aligned}
\begin{pmatrix} \overline\pi^0\\\overline\eta\\\overline\eta'\\\overline a \end{pmatrix}=V
\begin{pmatrix}\tilde\pi^0\\\etais\\\etais^{\prime}\\ \tilde a\end{pmatrix}=
 \begin{pmatrix}
 1&-v_{12}&-v_{13}&-v_{14}\\
 v_{12}&1&-v_{23}&-v_{24}\\
 v_{13}&v_{23}&1&-v_{34}\\
 v_{41}&v_{42}&v_{43}&1+v_{44}
 \end{pmatrix} \begin{pmatrix}\tilde\pi^0\\\etais\\\etais^{\prime}\\ \tilde a\end{pmatrix}\,.
\end{aligned}
\label{eq:V}
\end{equation}
The rotation satisfies $V^{-1}=V^T$ to the accuracy of the expansion. The pure meson mixing coefficients $v_{12}$ and $v_{13}$ are given in Refs.~\cite{Gao:2022xqz,Gao:2025ib}, and they remain the same in the current study. When the averaged kaon mass squared is used, the linear IB term in the coefficient $v_{23}$ vanishes. In contrast, when taking the neutral kaon mass as in Ref.~\cite{Gao:2025ib}, it gives a nonzero $v_{23}$ at this order. We keep $v_{4i}$ and $v_{i4}$ $(i=1,2,3)$ up to $\mathcal{O}(1/f_a)$ and retain the $\mathcal{O}(1/f_a^2)$ term for $v_{44}=-\frac12(v_{41}^2+v_{42}^2+v_{43}^2)$. Each ALP--meson mixing coefficient has an isospin-symmetric (IS) part and a linear IB correction,
\begin{equation}
\begin{aligned}
v_{i4}=v_{i4}^{(0)}+v_{i4}^{(1)},\qquad
 v_{4i}=v_{4i}^{(0)}+v_{4i}^{(1)},\qquad i=1,2,3\,,
\end{aligned}
\label{eq:vsplit}
\end{equation}
where the superscripts $(0)$ and $(1)$ denote the IS part and the $\mathcal{O}(\epsilon)$ correction, respectively. The IS parts satisfy $v_{4i}^{(0)}=v_{i4}^{(0)}$, as in Ref.~\cite{Gao:2025ib}. The three independent coefficients are then given by
\begin{subequations}\label{eq:vIS}
\begin{equation}
\begin{aligned}
v_{41}^{(0)}&={}\frac{F}{4f_a(m_{a,0}^2-m_{\overline{\pi}}^2)}
 \bigg[(m_{a,0}^2+m_{\overline{\pi}}^2)c_\pi^0-(m_{a,0}^2-m_{\overline{\pi}}^2)Q_\pi\bigg]\,,
\end{aligned}
\label{eq:v14IS}
\end{equation}
\begin{equation}
\begin{aligned}
v_{42}^{(0)}&
 ={}\frac{FM_0^2\st}{\sqrt6f_a(m_{a,0}^2-m_{\overline \eta}^2)} +\frac{F(m_{a,0}^2+m_{\overline \eta}^2)}{4\sqrt3f_a(m_{a,0}^2-m_{\overline \eta}^2)}c_\eta^0-\frac F{4\sqrt3f_a}Q_\eta\,,
\end{aligned}
\label{eq:v24IS}
\end{equation}
\begin{equation}
\begin{aligned}
v_{43}^{(0)}&={}-\frac{FM_0^2\ct}{\sqrt6f_a(m_{a,0}^2-m_{\overline \eta'}^2)}+\frac{F(m_{a,0}^2+m_{\overline \eta'}^2)}{4\sqrt3f_a(m_{a,0}^2-m_{\overline \eta'}^2)}c_{\eta'}^0-\frac F{4\sqrt3f_a}Q_{\eta'}\,,
\end{aligned}
\label{eq:v34IS}
\end{equation}
\end{subequations}
where the combinations of ALP-quark couplings and quark rotation parameters are defined as
\begin{subequations}\label{eq:sixIBprojections}
\begin{equation}
\begin{aligned}
c_\pi^0&=c_u^0-c_d^0\,,
\end{aligned}
\end{equation}
\begin{equation}
\begin{aligned}
c_\eta^0&=(\ct-\sqrt2\st)(c_u^0+c_d^0)
                 -(2\ct+\sqrt2\st)c_s^0\,,
\end{aligned}
\label{eq:sixIBceta}
\end{equation}
\begin{equation}
\begin{aligned}
c_{\eta'}^0&=(\sqrt2\ct+\st)(c_u^0+c_d^0)
+(\sqrt2\ct-2\st)c_s^0\,,
\end{aligned}
\label{eq:sixIBcetap}
\end{equation}
\begin{equation}
\begin{aligned}
Q_\pi&=\kappa_u-\kappa_d\,,
\end{aligned}
\end{equation}
\begin{equation}
\begin{aligned}
Q_\eta&=(\ct-\sqrt2\st)(\kappa_u+\kappa_d)
                 -(2\ct+\sqrt2\st)\kappa_s\,,
\end{aligned}
\label{eq:sixIBQeta}
\end{equation}
\begin{equation}
\begin{aligned}
Q_{\eta'}&=(\sqrt2\ct+\st)(\kappa_u+\kappa_d)
                 +(\sqrt2\ct-2\st)\kappa_s\,.
\end{aligned}
\label{eq:sixIBQetap}
\end{equation}
\end{subequations}
Setting $c_q^0$ and $\kappa_q$ to zero reduces these expressions to those of Refs.~\cite{Gao:2022xqz,Gao:2025ib}. The ALP--pion mixing coefficient $v_{41}^{(0)}$ vanishes whenever $c_u^0=c_d^0$ and $\kappa_u=\kappa_d$. At first order in $\epsilon$, the six ALP--meson mixing coefficients are
\begin{subequations}\label{eq:sixIBcorr}
\begin{equation}
\begin{aligned}
v_{14}^{(1)}
 =&\frac{FM_0^2\epsilon}
 {3\sqrt2f_a(m_{a,0}^2-m_{\overline\pi}^2)}
 \left[
 \frac{\st(\ct-\sqrt2\st)}{m_{\overline\pi}^2-m_{\overline \eta}^2}
 -\frac{\ct(\sqrt2\ct+\st)}{m_{\overline\pi}^2-m_{\overline \eta'}^2}
 \right]
 \\*
 &+\frac{F\epsilon}{12f_a}
 \Bigg\{
 \frac{\ct-\sqrt2\st}{m_{\overline \eta}^2-m_{\overline\pi}^2}
 \left[
 Q_\eta-\frac{m_{a,0}^2+m_{\overline\pi}^2}
 {m_{a,0}^2-m_{\overline\pi}^2}c_\eta^0
 \right]
 \\*
 &+
 \frac{\sqrt2\ct+\st}{m_{\overline \eta'}^2-m_{\overline\pi}^2}
 \left[
 Q_{\eta'}-\frac{m_{a,0}^2+m_{\overline\pi}^2}
 {m_{a,0}^2-m_{\overline\pi}^2}c_{\eta'}^0
 \right]
 \Bigg\}\,,
\end{aligned}
\end{equation}
\begin{equation}
\begin{aligned}
v_{24}^{(1)}
 ={}&\frac{F\epsilon(\ct-\sqrt2\st)}
 {4\sqrt3f_a(m_{\overline \eta}^2-m_{\overline\pi}^2)}
 \left[
 \frac{m_{a,0}^2+m_{\overline \eta}^2}{m_{a,0}^2-m_{\overline \eta}^2}c_\pi^0-Q_\pi
 \right]\,,
\end{aligned}
\end{equation}
\begin{equation}
\begin{aligned}
v_{34}^{(1)}
 ={}&\frac{F\epsilon(\sqrt2\ct+\st)}
 {4\sqrt3f_a(m_{\overline \eta'}^2-m_{\overline\pi}^2)}
 \left[
 \frac{m_{a,0}^2+m_{\overline \eta'}^2}{m_{a,0}^2-m_{\overline \eta'}^2}c_\pi^0-Q_\pi
 \right]\,,
\end{aligned}
\end{equation}
\begin{equation}
\begin{aligned}
v_{41}^{(1)}
 ={}&\frac{FM_0^2\epsilon}
 {3\sqrt2f_a(m_{a,0}^2-m_{\overline\pi}^2)}
 \left[
 \frac{\st(\ct-\sqrt2\st)}{m_{a,0}^2-m_{\overline \eta}^2}
 -\frac{\ct(\sqrt2\ct+\st)}{m_{a,0}^2-m_{\overline \eta'}^2}
 \right]
 \\*
 &+\frac{F\epsilon\,m_{a,0}^2}
 {6f_a(m_{a,0}^2-m_{\overline\pi}^2)}
 \left[
 \frac{(\ct-\sqrt2\st)c_\eta^0}{m_{a,0}^2-m_{\overline \eta}^2}
 +\frac{(\sqrt2\ct+\st)c_{\eta'}^0}{m_{a,0}^2-m_{\overline \eta'}^2}
 \right]\,,
\end{aligned}
\end{equation}
\begin{equation}
\begin{aligned}
v_{42}^{(1)}
 ={}&\frac{F\epsilon\,m_{a,0}^2(\ct-\sqrt2\st)c_\pi^0}
 {2\sqrt3f_a(m_{a,0}^2-m_{\overline \eta}^2)(m_{a,0}^2-m_{\overline\pi}^2)}\,,
\end{aligned}
\end{equation}
\begin{equation}
\begin{aligned}
v_{43}^{(1)}
 ={}&\frac{F\epsilon\,m_{a,0}^2(\sqrt2\ct+\st)c_\pi^0}
 {2\sqrt3f_a(m_{a,0}^2-m_{\overline \eta'}^2)(m_{a,0}^2-m_{\overline\pi}^2)}\,.
\end{aligned}
\end{equation}
\end{subequations}
The ALP-gluon part only contributes to $v_{14}^{(1)}$ and $v_{41}^{(1)}$ in Eq.~\eqref{eq:sixIBcorr}, and the expressions agree with those in Ref.~\cite{Gao:2025ib}. For $v_{24}^{(1)}$, $v_{42}^{(1)}$, $v_{34}^{(1)}$, and $v_{43}^{(1)}$, the contributions from the ALP-gluon part vanish with our choice of the averaged kaon mass squared, simplifying the corresponding expressions in Ref.~\cite{Gao:2025ib}. The dependence on the quark field rotation $\kappa_q$ also cancels within each of the fourth-row matrix elements $v_{41}^{(1)}$, $v_{42}^{(1)}$, and $v_{43}^{(1)}$. The resulting LO ALP mass squared up to $\mathcal{O}(1/f_a^2)$ is
\begin{equation}
\begin{aligned}
m_{\overline a}^{\,2}&=m_{a,0}^2
 +\frac{F^2M_0^2}{6f_a^2}
 \left[
 1+\frac{M_0^2\st^2}{m_{a,0}^2-m_{\overline \eta}^2}
 +\frac{M_0^2\ct^2}{m_{a,0}^2-m_{\overline \eta'}^2}
 \right] \\
 &+\frac{F^2m_{a,0}^2}{12f_a^2}
 \Bigg[
 \frac{3m_{\overline\pi}^2(c_\pi^0)^2}
 {m_{a,0}^2-m_{\overline\pi}^2}
+
 \frac{m_{\overline \eta}^2(c_\eta^0)^2+2\sqrt2M_0^2\st c_\eta^0}
 {m_{a,0}^2-m_{\overline \eta}^2}
 +\frac{m_{\overline \eta'}^2(c_{\eta'}^0)^2-2\sqrt2M_0^2\ct c_{\eta'}^0}
 {m_{a,0}^2-m_{\overline \eta'}^2}
 \Bigg]\\&+\frac{F^2\epsilon\,m_{a,0}^2c_\pi^0}
 {6f_a^2(m_{a,0}^2-m_{\overline\pi}^2)}
 \Bigg[
 \frac{(\ct-\sqrt2\st)
 (m_{a,0}^2c_\eta^0+\sqrt2M_0^2\st)}
 {m_{a,0}^2-m_{\overline \eta}^2}
+
 \frac{(\sqrt2\ct+\st)
 (m_{a,0}^2c_{\eta'}^0-\sqrt2M_0^2\ct)}
 {m_{a,0}^2-m_{\overline \eta'}^2}
 \Bigg]\,.
\label{eq:LOeta}
\end{aligned}
\end{equation}
We explicitly verify that the $\kappa_q$ dependence cancels in Eq.~\eqref{eq:LOeta}. The term within the first square bracket is contributed by the anomalous ALP-gluon interaction and agrees with the result in Ref.~\cite{Gao:2025ib}. The remaining correction is proportional to $m_{a,0}^2$, so that the $c_q^0$ dependence drops out in the QCD-axion limit. In that limit, taking $M_0\to\infty$ recovers the LO $SU(3)$ result~\cite{Lu:2020rhp}, and subsequently taking $m_s\to\infty$ gives the $SU(2)$ result~\cite{GrillidiCortona:2015jxo}. The LO neutral-meson masses $m_{\overline\pi}$, $m_{\overline\eta}$, and $m_{\overline\eta'}$ enter at their IS values, since their first IB corrections are quadratic in $\epsilon$.

\subsection{Next-to-leading order mixing}

The NLO operators introduce kinetic and mass mixing among the LO eigenstates $\overline\phi=(\overline\pi^0,\overline\eta,\overline\eta',\overline a)^T$. To determine the additional field transformation, we expand the NLO Lagrangian in Eq.~\eqref{eq.lagnlo} in the basis of $\overline\phi$ and add the resulting terms to the LO quadratic Lagrangian,
\begin{equation}
\begin{aligned}
\mathcal{L}_{\rm NLO}^{\rm bilinear}&=\dfrac{1+\delta \mathcal K_{\overline\eta\,\overline\eta}}{2}\partial_{\mu}\overline\eta\partial^{\mu}\overline\eta+\dfrac{1+\delta\mathcal K_{\overline\eta'\overline\eta'}}{2}\partial_{\mu}\overline{\eta}'\partial^{\mu}\overline{\eta}'
+\delta \mathcal K_{\overline\eta\,\overline\eta'}\partial_{\mu}\overline\eta\partial^{\mu}\overline{\eta}'-\dfrac{m^{2}_{{\overline\eta}}+\delta \mathcal M_{\overline\eta\,\overline\eta}}{2}\overline\eta\,\overline\eta\\
&-\dfrac{m^{2}_{{\overline{\eta}'}}+\delta \mathcal M_{\overline\eta'\overline\eta'}}{2}\overline{\eta}'\,\overline{\eta}'-\delta \mathcal M_{\overline\eta\,\overline\eta'}\overline\eta\,\overline{\eta}' +\dfrac{1+\delta \mathcal K_{\overline\pi\,\overline\pi}}{2}\partial_{\mu}\overline{\pi}^{0}\partial^{\mu}\overline{\pi}^{0}+\delta \mathcal K_{\overline\pi\,\overline\eta}\partial_{\mu}\overline{\pi}^{0}\partial^{\mu}\overline\eta+\delta \mathcal K_{\overline\pi\,\overline\eta'}
\partial_{\mu}\overline{\pi}^{0}\partial^{\mu}\overline{\eta}'\\
&-\dfrac{m_{\overline{\pi}}^{2}+\delta \mathcal M_{\overline\pi\,\overline \pi}}{2}\overline{\pi}^{0}\overline{\pi}^{0}-\delta \mathcal M_{\overline\pi\,\overline{\eta}}\overline{\pi}^{0}\overline{\eta}-\delta \mathcal M_{\overline\pi\,\overline{\eta}'}\overline{\pi}^{0}\overline{\eta}'+\dfrac{1+\delta \mathcal K_{\overline a\,\overline a}}{2}\partial_{\mu}\overline{a}\partial^{\mu}\overline{a}+\delta \mathcal K_{\overline \pi\, \overline a}\partial^{\mu}\overline{\pi}^{0}\partial_{\mu}\overline{a}\\&+\delta \mathcal K_{\overline \eta \,\overline a}\partial^{\mu}\overline\eta\partial_{\mu}\overline{a}
+\delta \mathcal K_{\overline\eta' \overline a}\partial^{\mu}\overline{\eta}'\partial_{\mu}\overline{a}-\dfrac{m^{2}_{\overline{a}}+\delta \mathcal M_{\overline a\,\overline a}}{2}\overline{a}\,\overline{a}-\delta \mathcal M_{\overline\pi\,\overline a}\overline{\pi}^{0}\overline{a}-\delta \mathcal M_{\overline\eta\,\overline a}\overline{\eta}\,\overline{a}-\delta \mathcal M_{\overline\eta'\overline a}\overline{\eta}'\overline{a}\,,
\label{eq:nlo-bilinear-total}
\end{aligned}
\end{equation}
where the $\delta\mathcal{K}_{ij}$ and $\delta\mathcal{M}_{ij}$ collect the NLO contributions proportional to $L_5$, $L_8$, $\Lambda_1$, and $\Lambda_2$. Using similar matrix notation as in Eq.~\eqref{eq:bilinear}, we write
\begin{equation}
\begin{aligned}
\mathcal{L}_{\rm NLO}^{\rm bilinear}
&=\frac12\partial_\mu\overline\phi\,^T(\mathbf1_{4\times 4}+\delta \mathcal K_{\text{NLO}})
\partial^\mu\overline\phi
-\frac12\overline\phi\,^T(\overline M^2+\delta \mathcal M_{\text{NLO}})\overline\phi\,,\\
{\overline M}^2&=\diag(m_{\overline\pi}^2,m_{\overline\eta}^2,
m_{\overline\eta'}^2,m_{\overline a}^2)\,.
\end{aligned}
\label{eq:nlo-bilinear}
\end{equation}
The matrix elements of $\delta\mathcal K_{\text{NLO}}$ and $\delta\mathcal M_{\text{NLO}}$ are read off from Eq.~\eqref{eq:nlo-bilinear-total}. The eight ALP-related coefficients up to $\mathcal{O}(\epsilon)$ are provided in Appendix~\ref{app:nlo-deltas}. Since $v_{12}$ and $v_{13}$ are already of $\mathcal{O}(\epsilon)$, only the IS part of any factor multiplying them is needed. The same applies to factors with an explicit $\epsilon$. The pure meson coefficients up to the linear IB term agree with those in the Appendix of Ref.~\cite{Gao:2022xqz} and hence are not repeated here. 

The NLO mass eigenstates $\hat\phi=(\hat\pi^0,\hat\eta,\hat\eta',\hat a)^T$ result from the transformation
\begin{equation}
\begin{aligned}
\left( \begin{array}{c}
\hat{\pi}^0 \\   \hat{\eta}  \\  \hat{\eta}' \\ \hat{a} 
\end{array} \right) 
\,=\, &
\left( \begin{array}{cccc}
1   & -y_{12} & -y_{13} & -y_{14} \\ 
y_{12} & 1  & -y_{23} & -y_{24}  \\ 
y_{13} & y_{23} & 1  & -y_{34} \\ 
y_{14} & y_{24} & y_{34} & 1 
\end{array} \right)
\times 
 \\
 & 
\left( \begin{array}{cccc}
1- x_{11} & -x_{12} & -x_{13} & -x_{14} \\ 
-x_{12} & 1- x_{22} & -x_{23} & -x_{24}  \\ 
-x_{13} & -x_{23} & 1-x_{33} & -x_{34} \\ 
-x_{14} & -x_{24} & -x_{34} & 1-x_{44} 
\end{array} \right) \,
\left( \begin{array}{c}
\overline{\pi}^0 \\  \overline{\eta}  \\  \overline{\eta}' \\ \overline{a}
\end{array} \right)\,.
\end{aligned}
\label{eq.mixnlo}
\end{equation}
The transformation containing $x_{ij}$ canonically normalizes the kinetic terms. The subsequent rotation containing $y_{ij}$ diagonalizes the remaining mass matrix. Up to NLO in the $\delta$ counting and linear correction for the IB, the coefficients are 
\begin{equation}
\begin{aligned}
x_{ij}&=-\frac12(\delta \mathcal K_{\text{NLO}})_{ij},
\qquad i\leq j\,,\\
y_{ij}&=\frac{(\delta \mathcal M_{\text{NLO}})_{ij}+x_{ij}(m_i^2+m_j^2)}{m_j^2-m_i^2},
\qquad i<j\,,
\end{aligned}
\label{eq:nlo-xy}
\end{equation}
with $(m_1,m_2,m_3,m_4)=(m_{\overline\pi},m_{\overline\eta},m_{\overline\eta'},m_{a,0})$. The LO shift in $m_{\overline a}^2$ with respect to the bare ALP mass squared $m_{a,0}^2$ is of order $1/f_a^2$, so we can use $m_{\overline a}\simeq m_{a,0}$ in the LO and NLO mixing coefficients at the accuracy considered here. We decompose $x_{14/24/34}$ and $y_{14/24/34}$ as $x_{14/24/34}^{(0)}+x_{14/24/34}^{(1)}$ and $y_{14/24/34}^{(0)}+y_{14/24/34}^{(1)}$, where the superscripts $(0)$ and $(1)$ denote the IS and linear IB contributions, respectively. These decompositions will be used to express the ALP two-photon form factors later. 

For each neutral state $P$, the NLO squared-mass correction follows from the diagonal kinetic and mass coefficients,
\begin{equation}\label{eq.massnloax}
\begin{aligned}
m_{\hat{P}}^2 &= m_{\overline{P}}^2 + \delta \mathcal M_{\overline{P}\,\overline{P}} - m_{\overline{P}}^2 \delta \mathcal K_{\overline{P}\,\overline{P}}\,,\qquad P=\pi,\eta,\eta',a\,.
\end{aligned}
\end{equation} 
By keeping all the terms up to $\mathcal{O}(1/f_a^2)$, we find that the NLO part $\delta\mathcal M_{\overline a\,\overline a}-m_{a,0}^2\delta\mathcal K_{\overline a\,\overline a}$ is independent of $\kappa_q$. Combining the corrections up to NLO, we can write the squared ALP mass as
\begin{equation}\label{eq:mahatsq}
	m_{\hat{a}}^2 = m_{a,0}^2 + \frac{F^2}{f_a^2}\Delta^{\rm Tot}(m_{a,0}) = m_{a,\mathrm{QCD}}^2 + m_{a,0}^2\left\{1+\frac{F^2}{f_a^2}\left[\delta^{\rm LO}(m_{a,0})+\delta^{\rm NLO}(m_{a,0})\right]\right\}\,,
\end{equation}
where $\Delta^{\text{Tot}}(m_{a,0})$ denotes the sum of the LO and NLO shifts relative to the bare ALP mass squared $m_{a,0}^2$, after factoring out $F^2/f_a^2$, and can be obtained by combining the LO shift in Eq.~\eqref{eq:LOeta} with the NLO shift by taking $P=a$ in Eq.~\eqref{eq.massnloax}. In addition, the ALP mass squared can be decomposed into the two parts, the one caused by the anomalous ALP-gluon interaction, i.e., $m_{a,\mathrm{QCD}}^2$ in Eq.~(\ref{eq:mahatsq}), and the remaining contributions that are proportional to $m_{a,0}^2$. 
The chiral correction proportional to $m_{a,0}^2$ can also be decomposed into the LO and NLO parts, denoted by $\delta^{\rm LO}$ and $\delta^{\rm NLO}$, respectively. 
The explicit expression for $m_{a,\mathrm{QCD}}^2$ reads 
\begin{equation}
\begin{aligned}
m_{a,\mathrm{QCD}}^2
={}&\frac{F^2M_0^2}{6f_a^2}
\left[
1-M_0^2\left(
\frac{s_\theta^2}{m_{\overline\eta}^2}
+\frac{c_\theta^2}{m_{\overline\eta'}^2}
\right)
\right]\\
&+\frac{F^2M_0^2}{6f_a^2}
\left(\frac{16L_8M_0^2}{F^2}-2\Lambda_2\right)
\left[
1-M_0^2\left(
\frac{s_\theta^2}{m_{\overline\eta}^2}
+\frac{c_\theta^2}{m_{\overline\eta'}^2}
\right)
\right]^2 \,,
\end{aligned}
\label{eq:qcd-axion-mass-explicit}
\end{equation}
where the first and second lines give the LO and NLO results, respectively. 
The explicit form of $\delta^{\rm LO}(m_{a,0})$ is 
\begin{equation}
\begin{aligned}
\delta^{\rm LO}(m_{a,0})&={}
\frac{M_0^4}{6}\left[
\frac{\st^2}{m_{\overline\eta}^2(m_{a,0}^2-m_{\overline\eta}^2)}
+\frac{\ct^2}{m_{\overline\eta'}^2(m_{a,0}^2-m_{\overline\eta'}^2)}
\right]\\[0.25em]
&+\frac{1}{12}\Biggl[
\frac{3m_{\overline\pi}^2(c_\pi^0)^2}{m_{a,0}^2-m_{\overline\pi}^2}
+\frac{m_{\overline\eta}^2(c_\eta^0)^2
       +2\sqrt2M_0^2\st\,c_\eta^0}{m_{a,0}^2-m_{\overline\eta}^2}
+\frac{m_{\overline\eta'}^2(c_{\eta'}^0)^2
       -2\sqrt2M_0^2\ct\,c_{\eta'}^0}{m_{a,0}^2-m_{\overline\eta'}^2}
\Biggr]\\[0.25em]
&+\frac{\epsilon c_\pi^0}{6(m_{a,0}^2-m_{\overline\pi}^2)}
\Biggl[
\frac{(\ct-\sqrt2\st)(m_{a,0}^2c_\eta^0+\sqrt2M_0^2\st)}
     {m_{a,0}^2-m_{\overline\eta}^2}
+\frac{(\sqrt2\ct+\st)(m_{a,0}^2c_{\eta'}^0-\sqrt2M_0^2\ct)}
     {m_{a,0}^2-m_{\overline\eta'}^2}
\Biggr].
\end{aligned}
\label{eq:axion-delta-lo-explicit}
\end{equation}
For $\delta^{\rm NLO}(m_{a,0})$, we retain the mass-shift representation based on the quantities appearing in Eq.~\eqref{eq.massnloax}, since the full expansion of the mass and kinetic matrix elements is lengthy. After subtracting the NLO mass shift at $m_{a,0}=0$, it can be obtained through 
\begin{equation}
\begin{aligned}
\frac{m_{a,0}^2F^2}{f_a^2}\delta^{\rm NLO}(m_{a,0})
={}&
\delta\mathcal M_{\overline a\,\overline a}(m_{a,0})
-\delta\mathcal M_{\overline a\,\overline a}(0)
-m_{a,0}^2\,\delta\mathcal K_{\overline a\,\overline a}(m_{a,0})\,.
\end{aligned}
\label{eq:axion-delta-nlo}
\end{equation}
Since $m_{a,\mathrm{QCD}}^2\sim \mathcal{O}(1/f_a^2)$, the bare mass $m_{a,0}$ dominates the ALP mass, given that it is not very small. Similar to the LO case, we find that $m_{\hat{a}}^2$ is independent of the ALP-quark couplings $c_q^0$ for $m_{a,0}=0$, consistent with the fact that the QCD axion mass is completely driven by the anomalous axion-gluon interaction.

\section{Diphoton couplings of the neutral mesons and the ALP}
\label{sec:diphoton}

The field redefinitions derived in Sec.~\ref{sec:mixing-mass} give the diphoton vertices in the mass eigenstate basis. These vertices arise from the WZW terms in Eqs.~\eqref{eq.lagwzwlo} and \eqref{eq.lagwzwnlo} and the local ALP-photon term in Eq.~\eqref{eq:direct-lagrangian}. For brevity, we write the physical states as $\phi=(\pi^0,\eta,\eta',a)^T$ in this section and in the phenomenological discussion. With $k_{1,2}$ and $\epsilon_{1,2}$ denoting the photon momenta and polarization vectors, the amplitude for $\phi\to\gamma(k_1)\gamma(k_2)$ reads
\begin{equation}
\begin{aligned}
T_{\phi\to \gamma\gamma} = e^2\varepsilon_{\mu\nu\rho\sigma} k_1^\mu \epsilon_1^\nu k_2^\rho \epsilon_2^{\sigma} F_{\phi\gamma\gamma}\,.
\end{aligned}
\label{eq.defTphigg}
\end{equation}
The form factor is decomposed as $F_{\phi\gamma\gamma}=F_{\phi\gamma\gamma}^{\rm LO}+F_{\phi\gamma\gamma}^{\rm NLO}$. At each $\delta$ order, we retain all the terms linear in strong isospin breaking. At LO, we apply the transformations in Eqs.~\eqref{eq:Ainverse}, \eqref{eq:R}, and \eqref{eq:V} to the LO WZW vertices and include the direct $c_{a\gamma\gamma}$ term for the $a\to\gamma\gamma$ decay. At NLO, the transformation in Eq.~\eqref{eq.mixnlo} supplies the terms linear in $x_{ij}$ and $y_{ij}$, and the NLO WZW Lagrangian in Eq.~\eqref{eq.lagwzwnlo} supplies the terms involving $t_1$ and $k_3$. Keeping one NLO insertion at a time, we obtain the form factor for $\pi^0\to\gamma\gamma$,
\begin{equation}
\begin{aligned}
F_{\pi^0\gamma\gamma}^{\rm LO}
 &=\frac{1}{4\pi^2F}\bigg[
 1-\frac{(\ct-2\sqrt2\st)v_{12}+(2\sqrt2\ct+\st)v_{13}}{\sqrt3}
 \bigg]\,,
\end{aligned}
\label{eq:photon-pi-lo}
\end{equation}
\begin{equation}
\begin{aligned}
F_{\pi^0\gamma\gamma}^{\rm NLO}
 =&\frac{1}{4\pi^2F}\bigg\{
 \bigg[1-\frac{(\ct-2\sqrt2\st)v_{12}+(2\sqrt2\ct+\st)v_{13}}{\sqrt3}\bigg]x_{11}
 \\
 &+\frac{\ct-2\sqrt2\st}{\sqrt3}(x_{12}-y_{12})
 +\frac{2\sqrt2\ct+\st}{\sqrt3}(x_{13}-y_{13})\bigg\} \\
 &-\frac{64t_1}{27F}\bigg\{
 9m_{\overline\pi}^2+15\epsilon
 -\sqrt3(7m_{\overline\pi}^2-4m_{\overline K}^2)(\ct v_{12}+\st v_{13})
 \\
 &+2\sqrt6(m_{\overline K}^2+2m_{\overline\pi}^2)
 (\st v_{12}-\ct v_{13})\bigg\}
 -\frac{64\sqrt6k_3}{3F}(\st v_{12}-\ct v_{13})\,.
\end{aligned}
\label{eq:photon-pi-wzw}
\end{equation}
The same procedure gives the $\eta\to\gamma\gamma$ form factor,
\begin{equation}
\begin{aligned}
F_{\eta\gamma\gamma}^{\rm LO}
 &=\frac{\ct-2\sqrt2\st+\sqrt3v_{12}}{4\sqrt3\pi^2F}\,,
\end{aligned}
\label{eq:photon-eta-lo}
\end{equation}
\begin{equation}
\begin{aligned}
F_{\eta\gamma\gamma}^{\rm NLO}
 =&\frac{1}{4\sqrt3\pi^2F}\bigg\{
 (\ct-2\sqrt2\st)x_{22}+(2\sqrt2\ct+\st)(x_{23}-y_{23})
 \\
 &+\sqrt3\big[x_{12}+y_{12}+v_{12}x_{22}
 +v_{13}(x_{23}-y_{23})\big]\bigg\} \\
 &-\frac{64t_1}{27F}\bigg\{
 9m_{\overline\pi}^2v_{12}
 +\sqrt3(7m_{\overline\pi}^2-4m_{\overline K}^2)\ct
 \\
 &-2\sqrt6(m_{\overline K}^2+2m_{\overline\pi}^2)\st
 +3\sqrt3\epsilon(\ct-\sqrt2\st)\bigg\}
 +\frac{64\sqrt6k_3}{3F}\st\,,
\end{aligned}
\label{eq:photon-eta-wzw}
\end{equation}
and for $\eta'\to\gamma\gamma$ we find
\begin{equation}
\begin{aligned}
F_{\eta'\gamma\gamma}^{\rm LO}
 &=\frac{2\sqrt2\ct+\st+\sqrt3v_{13}}{4\sqrt3\pi^2F}\,,
\end{aligned}
\label{eq:photon-etap-lo}
\end{equation}
\begin{equation}
\begin{aligned}
F_{\eta'\gamma\gamma}^{\rm NLO}
 =&\frac{1}{4\sqrt3\pi^2F}\bigg\{
 (2\sqrt2\ct+\st)x_{33}+(\ct-2\sqrt2\st)(x_{23}+y_{23})
 \\
 &+\sqrt3\big[x_{13}+y_{13}+v_{13}x_{33}
 +v_{12}(x_{23}+y_{23})\big]\bigg\} \\
 &-\frac{64t_1}{27F}\bigg\{
 9m_{\overline\pi}^2v_{13}
 +\sqrt3(7m_{\overline\pi}^2-4m_{\overline K}^2)\st
 \\
 &+2\sqrt6(m_{\overline K}^2+2m_{\overline\pi}^2)\ct
 +3\sqrt3\epsilon(\st+\sqrt2\ct)\bigg\}
 -\frac{64\sqrt6k_3}{3F}\ct\,.
\end{aligned}
\label{eq:photon-etap-wzw}
\end{equation}
In the ALP form factor, $v_{12}$, $v_{13}$, and explicit factors of $\epsilon$ already count as first order in isospin breaking. When $v_{4i}$, $x_{4i}$, or $y_{4i}$ multiplies one of these IB terms, only its IS part contributes at the order considered. Up to $\mathcal{O}(1/f_a)$, the $a\gamma\gamma$ form factor reads
\begin{equation}
\begin{aligned}
F_{a\gamma\gamma}^{\rm LO}
 =&-\frac{1}{8\pi^2 f_a}\frac{E}{N}
 +\frac{4\kappa_u+\kappa_d+\kappa_s}{12\pi^2f_a}
 \\
 &+\frac{1}{4\sqrt3\pi^2F}\bigg[
 \sqrt3(a_{14}+v_{41})+a_{24}+2\sqrt2a_{34}
 \\
 &+(\ct-2\sqrt2\st)v_{42}
 +(2\sqrt2\ct+\st)v_{43}\bigg]\,,
\end{aligned}
\label{eq:photon-a-lo}
\end{equation}
\begin{equation}
\begin{aligned}
F_{a\gamma\gamma}^{\rm NLO}
 =&\frac{1}{4\sqrt3\pi^2F}\bigg\{
 \sqrt3(x_{14}+y_{14})
 +(\ct-2\sqrt2\st)(x_{24}+y_{24})
 \\
 &+(2\sqrt2\ct+\st)(x_{34}+y_{34})
 \\
 &-\bigg[(\ct-2\sqrt2\st)v_{12}+(2\sqrt2\ct+\st)v_{13}\bigg]
 (x_{14}^{(0)}+y_{14}^{(0)})
 \\
 &+\sqrt3v_{12}(x_{24}^{(0)}+y_{24}^{(0)})
 +\sqrt3v_{13}(x_{34}^{(0)}+y_{34}^{(0)})\bigg\} \\
 &-\frac{64t_1}{27F}\bigg\{
 9m_{\overline\pi}^2(a_{14}+v_{41}) +\sqrt3(7m_{\overline\pi}^2-4m_{\overline K}^2)
 (a_{24}+\ct v_{42}+\st v_{43})
 \\
 &+2\sqrt6(m_{\overline K}^2+2m_{\overline\pi}^2)
 (a_{34}-\st v_{42}+\ct v_{43})
 \\
 &+\frac{3F}{f_a}\bigg[m_{\overline\pi}^2(4\kappa_u+\kappa_d)
 +(2m_{\overline K}^2-m_{\overline\pi}^2)\kappa_s\bigg]
 \\
 &+3\epsilon\bigg[
 5(a_{14}+v_{41}^{(0)})
 +\sqrt3(a_{24}+\ct v_{42}^{(0)}+\st v_{43}^{(0)})
 \\
 &+\sqrt6(a_{34}-\st v_{42}^{(0)}+\ct v_{43}^{(0)})
 +\frac{F}{f_a}(4\kappa_u-\kappa_d)\bigg]\bigg\}
 \\
 &-\frac{64k_3}{3F}\bigg[
 \sqrt6(a_{34}-\st v_{42}+\ct v_{43})
 -\frac{F}{f_a}(1-\kappa_u-\kappa_d-\kappa_s)\bigg]\,.
\end{aligned}
\label{eq:photon-a-wzw}
\end{equation}
The $a\gamma\gamma$ form factors reduce to those of Ref.~\cite{Gao:2022xqz} in the isospin limit with $c_q^0=c_{a\gamma\gamma}^{0}=0$. Since the averaged kaon mass is adopted, the IB correction terms are different from the expressions in Ref.~\cite{Gao:2025ib}, which uses the neutral kaon mass. Differentiating the full ALP form factor with respect to the rotation parameters $\kappa_{q=u,d,s}$ tests the cancellation discussed in Sec.~\ref{sec:framework}. Up to NLO in the $\delta$ counting and to first order in $\epsilon$ and $1/f_a$, we explicitly verify that $\partial F_{a\gamma\gamma}/\partial \kappa_{u,d,s} = 0$. 
The sum of the direct and mixing contributions is thus demonstrated to be independent of $\kappa_q$. Alternatively, the $a\gamma\gamma$ coupling can be also defined as~\cite{GrillidiCortona:2015jxo,Lu:2020rhp}
\begin{equation}
g_{a\gamma\gamma} = -4\pi \alpha_{\rm em} F_{a\gamma\gamma}\,.
\end{equation}
To make the dependence of $g_{a\gamma\gamma}$ on the underlying ALP couplings explicit, we decompose  $g_{a\gamma\gamma}$ as 
\begin{equation}
\begin{aligned}
g_{a\gamma\gamma}
&=\frac{\alpha_{\rm em}}{2\pi f_a}
  \left[\frac{E}{N}-\hat c_{a\gamma\gamma}(m_{a,0})\right]\,,\\
\hat c_{a\gamma\gamma}(m_{a,0})
&=\hat c_{a\gamma\gamma}^{\mathrm{g}}(m_{a,0})
 +\sum_{q=u,d,s}c_q^0\,\hat c_{a\gamma\gamma}^{q}(m_{a,0})\,,
\end{aligned}
\label{gagg_Total}
\end{equation}
where $\hat c_{a\gamma\gamma}^{\rm g}$ stands for the contribution induced by the ALP-gluon interaction, and each $\hat c_{a\gamma\gamma}^{q}$ is obtained by collecting the terms proportional to the derivative ALP--quark coupling $c_q^0$ in the full expression for $\hat c_{a\gamma\gamma}$. Since $g_{a\gamma\gamma}$ starts at order $1/f_a$ and the shift of the ALP mass squared from its bare value $m_{a,0}^2$ is of order $1/f_a^2$, it is enough to evaluate the $g_{a\gamma\gamma}$ coupling at the bare mass to the accuracy used here. In the discussion below, the bare mass used in this approximation is simply denoted by $m_a$.

\section{Phenomenology of different axion benchmark models}
\label{sec:phenomenology}

In Ref.~\cite{Gao:2025ib}, we estimated the IB parameter $\epsilon=B(m_u-m_d)$ through $\epsilon=(m_{K^+}^2)_{\rm exp}-(m_{K^0}^2)_{\rm exp}-(m_{\pi^+}^2)_{\rm exp}+(m_{\pi^0}^2)_{\rm exp}\simeq-0.0051\,\text{GeV}^2$, which is pointed out by Ref.~\cite{Lin:2026hbw} to be crude and unable to reproduce the ratio of $m_u/m_d=0.462$ from PDG~\cite{ParticleDataGroup:2026mpi}. 
In this work, we adopt the PDG value of $m_u/m_d=0.462$ and approximate the IS combination by the physical neutral-pion mass, $B(m_u+m_d)\simeq(0.135\,\text{GeV})^2$. This gives $\epsilon\simeq-0.0067\,\text{GeV}^2$, which will be used as the phenomenological inputs in the following discussions. The five remaining parameters in the four-state mixing matrix, namely $F,L_5,L_8,\Lambda_1$ and $\Lambda_2$, are determined from fits to lattice data for the $\pi$, $K$, $\eta$, and $\eta'$ mesons~\cite{Gao:2022xqz}. Their values and uncertainties read 
\begin{equation}
\begin{gathered}
F=91.05^{+0.42}_{-0.44}\times 10^{-3}\,{\rm GeV},\quad L_5=1.68^{+0.05}_{-0.06}\times 10^{-3},
\\L_8=0.88^{+0.04}_{-0.04}\times 10^{-3},\quad \Lambda_1=-0.17^{+0.05}_{-0.05},\quad \Lambda_2=0.06^{+0.08}_{-0.09}\,.
\end{gathered}\label{parameters}
\end{equation}
Because the pure meson matrix elements and parameter values agree with those of Ref.~\cite{Gao:2022xqz}, the mass corrections and uncertainties for $m_{\hat\pi}$, $m_{\hat\eta}$, and $m_{\hat\eta'}$ are unchanged and are not repeated here. For the meson masses, the LO values of $m_{\overline{\pi}}$ and $m_{\overline{K}}$, extracted from the NLO pion and kaon masses, are used in the LO contributions to the physical quantities and mixing coefficients, whereas their physical values are used in the NLO contributions. By contrast, $m_{\overline{\eta}}$ and $m_{\overline{\eta}'}$ are evaluated from their LO expressions in Eq.~\eqref{eq:metaLO} in both the LO and NLO parts of various quantities. Throughout this work, we fix the parameter $M_0$ at $0.82\,\mathrm{GeV}$ as done in Ref.~\cite{Gao:2022xqz}. 

To calculate the diphoton amplitudes, the values of the NLO LECs $t_1$ and $k_3$ of the WZW interactions are required. Owing to the change from the neutral kaon mass used in Ref.~\cite{Gao:2025ib} to the averaged kaon mass adopted here, we need to refit the former two LECs to the experimental decay widths of $\pi^0,\eta,\eta'\to\gamma\gamma$. The two parameters can well reproduce the three experimental inputs and the fitted values are $t_1=-(3.78\pm2.38)\times10^{-4}\,{\rm GeV}^{-2}$ and $k_3=(1.21\pm0.23)\times10^{-4}$. These values differ only slightly from those reported in Ref.~\cite{Gao:2025ib}.
Separating the IS and linear IB contributions, the resulting theoretical predictions for $\pi^0/\eta/\eta'\to\gamma\gamma$, with uncertainties induced by $t_1$ and $k_3$, are
\begin{eqnarray}
F_{\pi^0\gamma\gamma}&=& \big[(0.276\pm 0.001)^{\text{IS}}+ (5.9\pm 0.8)^{\text{IB}}\times 10^{-3}\big]=0.282 \pm 0.001\text{ GeV}^{-1}\,, \\
F_{\eta\gamma\gamma}&=& \big[(0.278\pm 0.009)^{\text{IS}} - (3.0\pm 0.3)^{\text{IB}}\times 10^{-3}\big]=0.275\pm 0.009\text{ GeV}^{-1}\,,  \\ 
F_{\eta'\gamma\gamma}&=& \big[(0.342\pm 0.012)^{\text{IS}} - (0.2\pm 0.2)^{\text{IB}}\times 10^{-3}\big]=0.342\pm 0.012\text{ GeV}^{-1}\,.
\end{eqnarray}

For the QCD axion case, the form factor $F_{a\gamma\gamma}$ should be evaluated by taking $m_a=0$ to the accuracy specified in Sec.~\ref{sec:diphoton}, which gives 
\begin{eqnarray}
F_{a\gamma\gamma}&=& -\frac{1}{8\pi^2 f_a}\frac{E}{N}+
\frac{(20.40\pm 0.17)^{\text{IS}}+(4.57\pm 0.03)^{\text{IB}}}{f_a}\times 10^{-3} \nonumber\\
&=&-\frac{1}{8\pi^2 f_a}\frac{E}{N}+
\frac{24.97\pm 0.20}{f_a}\times 10^{-3},
\\
g_{a\gamma\gamma}&=&\frac{\alpha_{em}}{2\pi f_a} \bigg[ \frac{E}{N}-(1.97 \pm 0.02)\bigg] \,.
\end{eqnarray}
The uncertainty has two sources: the fitted uncertainties of $t_1$ and $k_3$, and those of the five parameters $F,L_5,L_8,\Lambda_1,\Lambda_2$ obtained from lattice data. Both the IS and linear IB contributions agree well with the recent lattice calculation~\cite{Lin:2026hbw}. We also find that $c_q^0$ does not contribute to $F_{a\gamma\gamma}$ in the case of $m_a=0$. In other words, at the retained order in $1/f_a$, the QCD-axion form factor $F_{a\gamma\gamma}$ is independent of the axion-quark couplings $c_q^0$.

\begin{figure}[t]
    \centering
    \includegraphics[width=0.99\linewidth]{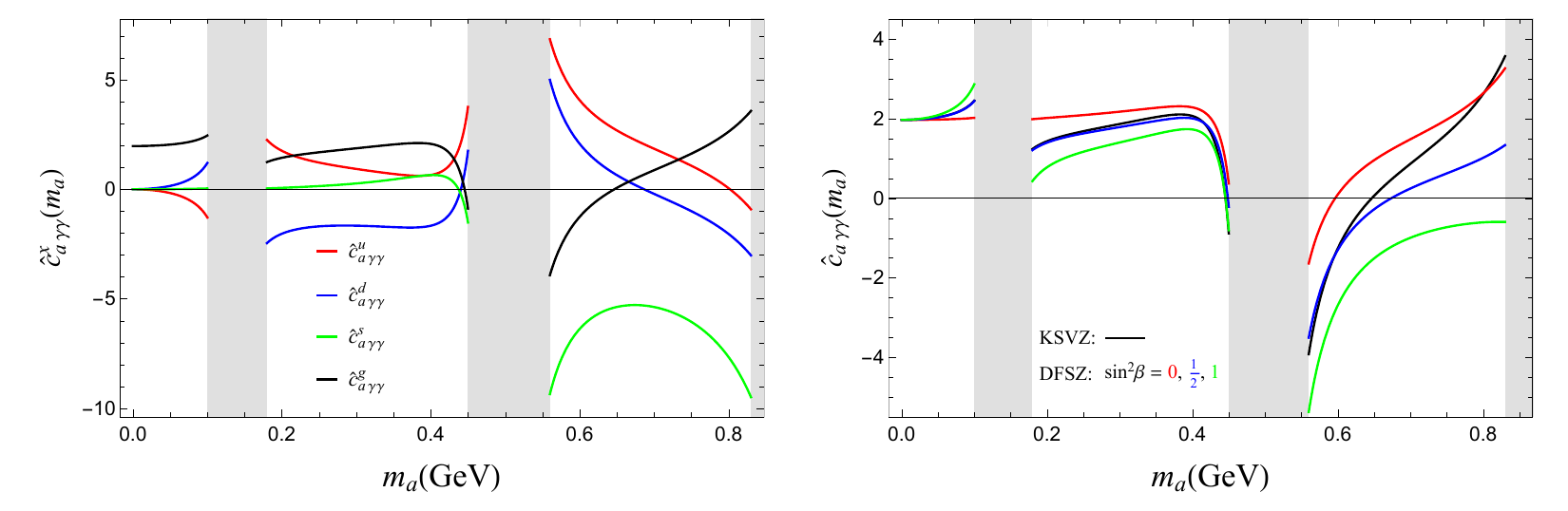}
    \caption{Left: $\hat{c}_{a\gamma\gamma}^x$ defined in Eq.~(\ref{gagg_Total}) with $x=\mathrm{g}$ (black), $u$ (red), $d$ (blue), and $s$ (green) as functions of $m_a$. Right: $\hat{c}_{a\gamma\gamma}$ as a function of $m_a$ with different values of $c_q^0$. Four types of ALP-quark couplings, that are KSVZ-like (black) and DFSZ-like parameters with $\sin^2\beta=0$ (red), $\frac{1}{2}$ (blue), $1$ (green), are illustrated in the right panel.}
    \label{gaggxbeta}
\end{figure}

When considering the ALP case with finite $m_a$, we show $\hat{c}_{a\gamma\gamma}^x(m_a)$ defined in Eq.~(\ref{gagg_Total}) with $x=\mathrm{g},u,d,s$, i.e., the coefficients of the ALP-gluon and ALP-quark couplings in the $a\gamma\gamma$ form factors, in the left panel of Fig.~\ref{gaggxbeta}. The gray regions indicate the mass ranges in which the ALP is nearly degenerate with the corresponding neutral mesons. Because the mixing coefficients contain terms proportional to $1/(m_a^2-m_{\overline P}^2)$, the nondegenerate perturbative expansion becomes unreliable in these regions, and no predictions are shown there. The three curves in the left panel of Fig.~\ref{gaggxbeta} labeled by $\hat{c}_{a\gamma\gamma}^{u,d,s}$ illustrate that the $c_q^0$ contribution to $g_{a\gamma\gamma}$ vanishes as $m_{a}\to 0$, and in this case $g_{a\gamma\gamma}$ is dominated by the $aG\widetilde{G}$ interaction, apart from the possible $E/N$ term. However, as $m_a$ increases, the contribution from the ALP-quark couplings $c_q^0$ can compete with the ALP-gluon $aG\widetilde{G}$ contribution when the $c_q^0$ couplings are $\mathcal{O}(1)$. 
The right panel of Fig.~\ref{gaggxbeta} additionally shows $\hat{c}_{a\gamma\gamma}(m_a)$, the total contribution from the ALP-gluon and ALP-quark interactions to $g_{a\gamma\gamma}$, as a function of $m_a$. Here we consider four different scenarios for $c_q^0$, namely the KSVZ-type interaction with $c_q^0=0$ and the DFSZ-type interactions with $\sin^2\beta = 0,1/2,1$. Different values of $c_q^0$ make no difference in the low-$m_a$ regime, which again illustrates the dominance of the $aG\widetilde{G}$ contribution in this regime. When $m_a$ becomes large, different values of $c_q^0$ give rather different results.

\begin{figure}
\centering
    \includegraphics[width=0.99\linewidth]{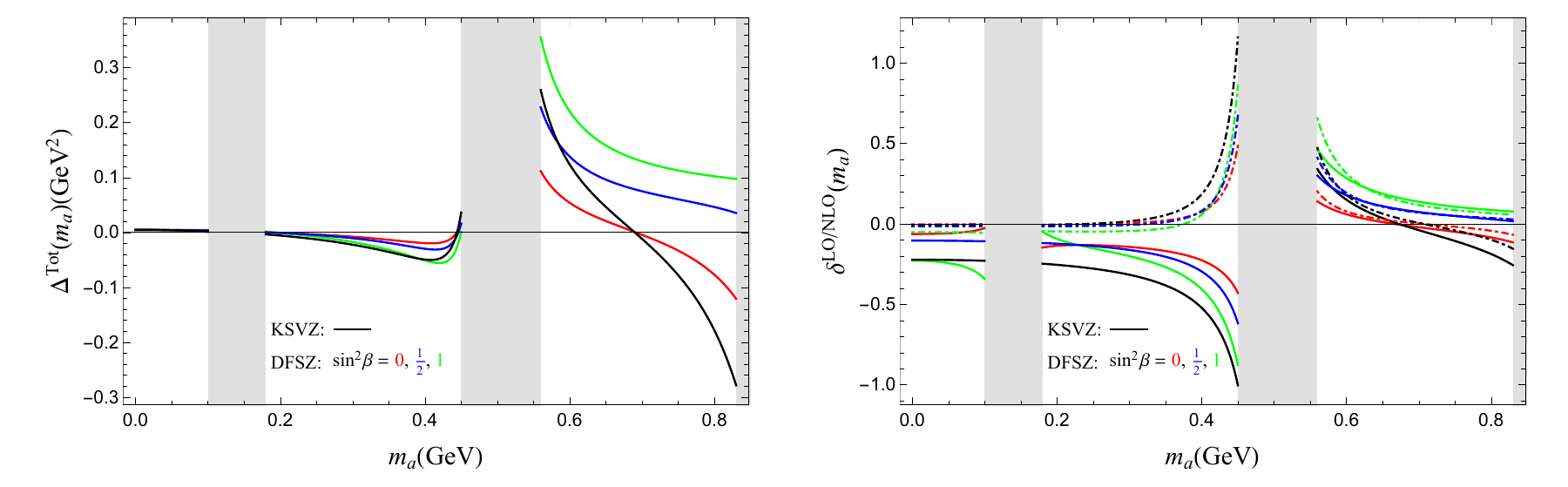}
\caption{ALP mass correction $\Delta^{\rm Tot}$ (left panel) and $\delta^{\rm LO/NLO}$ (right panel with LO/NLO denoted as solid/dashed line) defined in Eq.~\eqref{eq:mahatsq} as functions of $m_a$. Same ALP-interaction scenarios are considered as in Fig.~\ref{gaggxbeta}.}
\label{mabeta}
\end{figure}

Finally, we analyze the different contributions to the ALP mass correction to its bare value $m_{a,0}$. The results are shown in Fig.~\ref{mabeta} for the same choices of $c_q^0$ as in Fig.~\ref{gaggxbeta}. The left panel shows the total correction to the squared ALP mass up to NLO, with the overall factor $F^2/f_a^2$ in Eq.~\eqref{eq:mahatsq} removed. The curves corresponding to different choices of $c_q^0$ converge as $m_a\to 0$, indicating that the contribution proportional to $c_q^0$ vanishes in this limit. In the QCD-axion limit, we obtain $m_{a,\rm QCD}=(5.96+0.12)\times10^{-3}\,\text{GeV}^2/f_a$, where the two terms in parentheses are the LO and NLO contributions, respectively. The right panel of Fig.~\ref{mabeta} shows the separate coefficients $\delta^{\rm LO}$ and $\delta^{\rm NLO}$  that govern the correction proportional to $m_{a,0}^2$ in Eq.~\eqref{eq:mahatsq}. These coefficients show different mass dependences for different choices of $c_q^0$, indicating that both the $aG\widetilde{G}$ interaction and the derivative ALP-quark couplings can give appreciable contributions to the ALP mass correction.

\section{Summary}
\label{sec:summary}

In this work, we calculate the mixing of the ALP with the $\pi^0$, $\eta$, and $\eta'$ mesons, as well as their couplings to two photons, up to NLO in $U(3)$ \chpt. Compared with the previous studies in Refs.~\cite{Gao:2022xqz,Gao:2025ib}, which included only the model-independent $aG\widetilde{G}$ interaction, we extend the calculations by incorporating the derivative couplings of the ALP to the axial-vector quark currents. We perturbatively normalize the kinetic terms of the ALP, $\pi^0$, $\eta$, and $\eta'$ fields and diagonalize their mass mixing order by order within the $U(3)$ $\delta$ expansion. Throughout the calculation, the general parameter $\kappa_q$ introduced by the redefinition of the quark fields is retained. At the accuracy considered, all the $\kappa_q$ dependences are demonstrated to be cancelled for both the ALP mass correction and the diphoton amplitude, verifying the correctness of our calculation.

In the phenomenological discussion, we use the chiral LECs $F,L_5,L_8,\Lambda_1,\Lambda_2$ determined in Ref.~\cite{Gao:2022xqz} and refit the NLO WZW couplings $t_1$ and $k_3$ to the experimental $\pi^0,\eta,\eta'\to\gamma\gamma$ rates. Furthermore, we optimize the estimate of the strong IB parameter $\epsilon$ by taking the quark-mass ratio as input. In the QCD-axion limit, we find that the axion-quark coupling $c_q^0$ contributes neither to the axion mass squared up to $\mathcal{O}(1/f_a^2)$ nor to the axion-diphoton coupling $g_{a\gamma\gamma}$ up to $\mathcal{O}(1/f_a)$. Numerically, we obtain $m_{a,\rm QCD}=6.08\times10^{-3}\,\mathrm{GeV}^2/f_a$ for the axion mass and $g_{a\gamma\gamma}=\frac{\alpha_{\rm em}}{2\pi f_a}\left[\frac{E}{N}-(1.97\pm0.02)\right]$ for the diphoton coupling. The model-independent axion-gluon contribution to the two-photon coupling agrees well with the recent lattice QCD result~\cite{Lin:2026hbw}.

In the ALP case, both the diphoton coupling $g_{a\gamma\gamma}$ and the ALP mass correction acquire the dependences on the ALP-quark couplings $c_q^0$. We consider the KSVZ-like and DFSZ-like ALP-quark interactions and present the ALP mass dependence of $g_{a\gamma\gamma}$ and the mass correction, excluding regions in which the ALP is nearly degenerate with the $\pi^0$, $\eta$, or $\eta'$. At low ALP masses, the numerical predictions of the different benchmark models are close, whereas at higher masses they develop pronounced dependences on the $c_q^0$. 
The general mixing formulas for the ALP and $\pi^0$, $\eta$, and $\eta'$ mesons provide useful theoretical input for future calculations of ALP-related processes, including meson-ALP scattering and various decays involving ALPs. 

\section*{Acknowledgements}

This work is supported in part by Hebei Natural Science Foundation under Grants No.~A2026205016, by National Natural Science Foundation of China (NSFC) under Grants No.~12475078, No.~12150013, No.~11975090, and by the Science Foundation of Hebei Normal University with Contract No.~L2023B09. 

\appendix
\section{ALP-related next-to-leading-order bilinear coefficients}
\label{app:nlo-deltas}
We give the four kinetic coefficients $\delta\mathcal K_{\overline P\,\overline a}$ and the four mass coefficients $\delta\mathcal M_{\overline P\,\overline a}$ of Eq.~\eqref{eq:nlo-bilinear-total}, with $P=\pi,\eta,\eta',a$. Each coefficient includes its IS part and the $\mathcal{O}(\epsilon)$ correction. The expressions depend on the ALP-quark couplings and on the quark rotation $\kappa_q$. We use the $a_{ij}$ defined in the LO kinetic transformation to express terms that would otherwise contain $c_q$ explicitly.

\begingroup
\small
\allowdisplaybreaks[1]

\refstepcounter{equation}
\begin{align*}
\delta\mathcal K_{\overline a\, \overline a}={}&\frac{8\,L_5}{3F^2}\Bigl\{3\,m_{\overline\pi}^{2}\,(v_{41}^{(0)}-a_{14})^2 +m_{\overline\pi}^{2}\,\Bigl[(\ct-\sqrt2\,\st)\,v_{42}^{(0)}+(\sqrt2\,\ct+\st)\,v_{43}^{(0)}-a_{24}-\sqrt2\,a_{34}\Bigr]^2\\*
&\qquad +\bigl(m_{\overline K}^{2}-\frac{m_{\overline\pi}^{2}}{2}\bigr)\,\Bigl[-(2\,\ct+\sqrt2\,\st)\,v_{42}^{(0)}+(\sqrt2\,\ct-2\,\st)\,v_{43}^{(0)}+2\,a_{24}-\sqrt2\,a_{34}\Bigr]^2\Bigr\}\\*
&+\Lambda_1\,\bigg[a_{34}-\st\,v_{42}^{(0)}+\ct\,v_{43}^{(0)}-\frac{F}{\sqrt6\,f_a}\,(1-\kappa_u-\kappa_d-\kappa_s)\bigg]^2\\
&+\frac{16\,L_5}{3F^2}\Bigl\{3\,m_{\overline\pi}^{2}\,(v_{41}^{(0)}-a_{14})\,v_{41}^{(1)}\\
&\qquad +m_{\overline\pi}^{2}\,\Bigl[(\ct-\sqrt2\,\st)\,v_{42}^{(0)}+(\sqrt2\,\ct+\st)\,v_{43}^{(0)}-a_{24}-\sqrt2\,a_{34}\Bigr]\\
&\qquad \times \Bigl[(\ct-\sqrt2\,\st)\,v_{42}^{(1)}+(\sqrt2\,\ct+\st)\,v_{43}^{(1)}\Bigr]\\
&\qquad +\bigl(m_{\overline K}^{2}-\frac{m_{\overline\pi}^{2}}{2}\bigr)\,\Bigl[-(2\,\ct+\sqrt2\,\st)\,v_{42}^{(0)}+(\sqrt2\,\ct-2\,\st)\,v_{43}^{(0)}+2\,a_{24}-\sqrt2\,a_{34}\Bigr]\\
&\qquad \times \Bigl[-(2\,\ct+\sqrt2\,\st)\,v_{42}^{(1)}+(\sqrt2\,\ct-2\,\st)\,v_{43}^{(1)}\Bigr]\\
&\qquad +\sqrt3\,\epsilon\,(v_{41}^{(0)}-a_{14})\,\Bigl[(\ct-\sqrt2\,\st)\,v_{42}^{(0)}+(\sqrt2\,\ct+\st)\,v_{43}^{(0)}-a_{24}-\sqrt2\,a_{34}\Bigr]\Bigr\}\\
&+2\,\Lambda_1\,\bigg[a_{34}-\st\,v_{42}^{(0)}+\ct\,v_{43}^{(0)}-\frac{F}{\sqrt6\,f_a}\,(1-\kappa_u-\kappa_d-\kappa_s)\bigg]\,(-\st\,v_{42}^{(1)}+\ct\,v_{43}^{(1)})\,.
\tag{\theequation}\label{eq:nlo-delta-kaa}
\end{align*}

\refstepcounter{equation}
\begin{align*}
\delta\mathcal K_{\overline \pi\, \overline a}={}&\frac{8\,L_5\,m_{\overline\pi}^{2}}{F^2}\,(v_{41}^{(0)}-a_{14})+\frac{8\,L_5}{3F^2}\Bigl\{3\,m_{\overline\pi}^{2}\,v_{41}^{(1)}\\*
&\qquad +\sqrt3\,\epsilon\,\Bigl[(\ct-\sqrt2\,\st)\,v_{42}^{(0)}+(\sqrt2\,\ct+\st)\,v_{43}^{(0)}-a_{24}-\sqrt2\,a_{34}\Bigr]\\*
&\qquad -m_{\overline\pi}^{2}\,\Bigl[(\ct-\sqrt2\,\st)\,v_{12}+(\sqrt2\,\ct+\st)\,v_{13}\Bigr]\\
&\qquad \times \Bigl[(\ct-\sqrt2\,\st)\,v_{42}^{(0)}+(\sqrt2\,\ct+\st)\,v_{43}^{(0)}-a_{24}-\sqrt2\,a_{34}\Bigr]\\
&\qquad +(m_{\overline K}^{2}-\frac{m_{\overline\pi}^{2}}{2})\,\Bigl[(2\,\ct+\sqrt2\,\st)\,v_{12}-(\sqrt2\,\ct-2\,\st)\,v_{13}\Bigr]\\
&\qquad \times \Bigl[-(2\,\ct+\sqrt2\,\st)\,v_{42}^{(0)}+(\sqrt2\,\ct-2\,\st)\,v_{43}^{(0)}+2\,a_{24}-\sqrt2\,a_{34}\Bigr]\Bigr\}\\
&+\Lambda_1\,(\st\,v_{12}-\ct\,v_{13})\,\bigg[a_{34}-\st\,v_{42}^{(0)}+\ct\,v_{43}^{(0)}-\frac{F}{\sqrt6\,f_a}\,(1-\kappa_u-\kappa_d-\kappa_s)\bigg]\,.
\tag{\theequation}\label{eq:nlo-delta-kpia}
\end{align*}

\refstepcounter{equation}
\begin{align*}
\delta\mathcal K_{\overline \eta\, \overline a}={}&\frac{8\,L_5}{3F^2}\Bigl\{m_{\overline\pi}^{2}\,(\ct-\sqrt2\,\st)\,\Bigl[(\ct-\sqrt2\,\st)\,v_{42}^{(0)}+(\sqrt2\,\ct+\st)\,v_{43}^{(0)}-a_{24}-\sqrt2\,a_{34}\Bigr]\\*
&\qquad -\bigl(m_{\overline K}^{2}-\frac{m_{\overline\pi}^{2}}{2}\bigr)\,(2\,\ct+\sqrt2\,\st)\\*
&\qquad \times \Bigl[-(2\,\ct+\sqrt2\,\st)\,v_{42}^{(0)}+(\sqrt2\,\ct-2\,\st)\,v_{43}^{(0)}+2\,a_{24}-\sqrt2\,a_{34}\Bigr]\Bigr\}\\
&-\st\,\Lambda_1\,\bigg[a_{34}-\st\,v_{42}^{(0)}+\ct\,v_{43}^{(0)}-\frac{F}{\sqrt6\,f_a}\,(1-\kappa_u-\kappa_d-\kappa_s)\bigg]\\
&+\frac{8\,L_5}{3F^2}\Bigl\{m_{\overline\pi}^{2}\,(\ct-\sqrt2\,\st)\,\Bigl[(\ct-\sqrt2\,\st)\,v_{42}^{(1)}+(\sqrt2\,\ct+\st)\,v_{43}^{(1)}\Bigr]\\
&\qquad -\bigl(m_{\overline K}^{2}-\frac{m_{\overline\pi}^{2}}{2}\bigr)\,(2\,\ct+\sqrt2\,\st)\,\Bigl[-(2\,\ct+\sqrt2\,\st)\,v_{42}^{(1)}+(\sqrt2\,\ct-2\,\st)\,v_{43}^{(1)}\Bigr]\\
&\qquad +\Bigl[3\,m_{\overline\pi}^{2}\,v_{12}+\sqrt3\,\epsilon\,(\ct-\sqrt2\,\st)\Bigr]\,(v_{41}^{(0)}-a_{14})\Bigr\} -\st\,\Lambda_1\,(-\st\,v_{42}^{(1)}+\ct\,v_{43}^{(1)})\,.
\tag{\theequation}\label{eq:nlo-delta-keta}
\end{align*}

\refstepcounter{equation}
\begin{align*}
\delta\mathcal K_{\overline \eta'\overline a}={}&\frac{8\,L_5}{3F^2}\Bigl\{m_{\overline\pi}^{2}\,(\sqrt2\,\ct+\st)\,\Bigl[(\ct-\sqrt2\,\st)\,v_{42}^{(0)}+(\sqrt2\,\ct+\st)\,v_{43}^{(0)}-a_{24}-\sqrt2\,a_{34}\Bigr]\\*
&\qquad +\bigl(m_{\overline K}^{2}-\frac{m_{\overline\pi}^{2}}{2}\bigr)\,(\sqrt2\,\ct-2\,\st)\\*
&\qquad \times \Bigl[-(2\,\ct+\sqrt2\,\st)\,v_{42}^{(0)}+(\sqrt2\,\ct-2\,\st)\,v_{43}^{(0)}+2\,a_{24}-\sqrt2\,a_{34}\Bigr]\Bigr\}\\
&+\ct\,\Lambda_1\,\bigg[a_{34}-\st\,v_{42}^{(0)}+\ct\,v_{43}^{(0)}-\frac{F}{\sqrt6\,f_a}\,(1-\kappa_u-\kappa_d-\kappa_s)\bigg]\\
&+\frac{8\,L_5}{3F^2}\Bigl\{m_{\overline\pi}^{2}\,(\sqrt2\,\ct+\st)\,\Bigl[(\ct-\sqrt2\,\st)\,v_{42}^{(1)}+(\sqrt2\,\ct+\st)\,v_{43}^{(1)}\Bigr]\\
&\qquad +\bigl(m_{\overline K}^{2}-\frac{m_{\overline\pi}^{2}}{2}\bigr)\,(\sqrt2\,\ct-2\,\st)\,\Bigl[-(2\,\ct+\sqrt2\,\st)\,v_{42}^{(1)}+(\sqrt2\,\ct-2\,\st)\,v_{43}^{(1)}\Bigr]\\
&\qquad +\Bigl[3\,m_{\overline\pi}^{2}\,v_{13}+\sqrt3\,\epsilon\,(\sqrt2\,\ct+\st)\Bigr]\,(v_{41}^{(0)}-a_{14})\Bigr\} +\ct\,\Lambda_1\,(-\st\,v_{42}^{(1)}+\ct\,v_{43}^{(1)})\,.
\tag{\theequation}\label{eq:nlo-delta-ketpa}
\end{align*}

\refstepcounter{equation}
\begin{align*}
\delta\mathcal M_{\overline a\, \overline a}={}&\frac{16\,L_8}{3F^2}\Bigg\{3\,m_{\overline\pi}^{4}\,\bigg[v_{41}^{(0)}+a_{14}+\frac{F}{2\,f_a}\,(\kappa_u-\kappa_d)\bigg]^2\\*
&\qquad +m_{\overline\pi}^{4}\,\bigg[(\ct-\sqrt2\,\st)\,v_{42}^{(0)}+(\sqrt2\,\ct+\st)\,v_{43}^{(0)}+a_{24}+\sqrt2\,a_{34}+\frac{\sqrt3\,F}{2\,f_a}\,(\kappa_u+\kappa_d)\bigg]^2\\*
&\qquad +2\,\bigl(m_{\overline K}^{2}-\frac{m_{\overline\pi}^{2}}{2}\bigr)^2\\
&\qquad \times \bigg[-(2\,\ct+\sqrt2\,\st)\,v_{42}^{(0)}+(\sqrt2\,\ct-2\,\st)\,v_{43}^{(0)}-2\,a_{24}+\sqrt2\,a_{34}+\frac{\sqrt3\,F}{f_a}\,\kappa_s\bigg]^2\Bigg\}\\
&+2\,\frac{\sqrt2\,\Lambda_2}{3}\,\bigg\{a_{34}-\st\,v_{42}^{(0)}+\ct\,v_{43}^{(0)}-\frac{F}{\sqrt6\,f_a}\,(1-\kappa_u-\kappa_d-\kappa_s)\bigg\}\\
&\qquad \times \bigg\{m_{\overline\pi}^{2}\,\bigg[(\ct-\sqrt2\,\st)\,v_{42}^{(0)}+(\sqrt2\,\ct+\st)\,v_{43}^{(0)}+a_{24}+\sqrt2\,a_{34}+\frac{\sqrt3\,F}{2\,f_a}\,(\kappa_u+\kappa_d)\bigg]\\
&\qquad +\bigl(m_{\overline K}^{2}-\frac{m_{\overline\pi}^{2}}{2}\bigr)\,\bigg[-(2\,\ct+\sqrt2\,\st)\,v_{42}^{(0)}+(\sqrt2\,\ct-2\,\st)\,v_{43}^{(0)}-2\,a_{24}+\sqrt2\,a_{34}\\
&\qquad +\frac{\sqrt3\,F}{f_a}\,\kappa_s\bigg]\bigg\} +\frac{32\,L_8}{3F^2}\Bigg\{3\,m_{\overline\pi}^{4}\,\bigg[v_{41}^{(0)}+a_{14}+\frac{F}{2\,f_a}\,(\kappa_u-\kappa_d)\bigg]\,v_{41}^{(1)}\\
&\qquad +m_{\overline\pi}^{4}\,\bigg[(\ct-\sqrt2\,\st)\,v_{42}^{(0)}+(\sqrt2\,\ct+\st)\,v_{43}^{(0)}+a_{24}+\sqrt2\,a_{34}+\frac{\sqrt3\,F}{2\,f_a}\,(\kappa_u+\kappa_d)\bigg]\\
&\qquad \times \Bigl[(\ct-\sqrt2\,\st)\,v_{42}^{(1)}+(\sqrt2\,\ct+\st)\,v_{43}^{(1)}\Bigr] +2\,\bigl(m_{\overline K}^{2}-\frac{m_{\overline\pi}^{2}}{2}\bigr)^2\\
&\qquad \times \bigg[-(2\,\ct+\sqrt2\,\st)\,v_{42}^{(0)}+(\sqrt2\,\ct-2\,\st)\,v_{43}^{(0)}-2\,a_{24}+\sqrt2\,a_{34}+\frac{\sqrt3\,F}{f_a}\,\kappa_s\bigg]\\
&\qquad \times \Bigl[-(2\,\ct+\sqrt2\,\st)\,v_{42}^{(1)}+(\sqrt2\,\ct-2\,\st)\,v_{43}^{(1)}\Bigr]\\
&\qquad +2\,\sqrt3\,m_{\overline\pi}^{2}\,\epsilon\,\bigg[v_{41}^{(0)}+a_{14}+\frac{F}{2\,f_a}\,(\kappa_u-\kappa_d)\bigg]\\
&\qquad \times \bigg[(\ct-\sqrt2\,\st)\,v_{42}^{(0)}+(\sqrt2\,\ct+\st)\,v_{43}^{(0)}+a_{24}+\sqrt2\,a_{34}+\frac{\sqrt3\,F}{2\,f_a}\,(\kappa_u+\kappa_d)\bigg]\Bigg\}\\
&+2\,\frac{\sqrt2\,\Lambda_2}{3}\Bigg\{\bigg[a_{34}-\st\,v_{42}^{(0)}+\ct\,v_{43}^{(0)}-\frac{F}{\sqrt6\,f_a}\,(1-\kappa_u-\kappa_d-\kappa_s)\bigg]\\
&\qquad \times \bigg[m_{\overline\pi}^{2}\,\big[(\ct-\sqrt2\,\st)\,v_{42}^{(1)}+(\sqrt2\,\ct+\st)\,v_{43}^{(1)}\big]+\bigl(m_{\overline K}^{2}-\frac{m_{\overline\pi}^{2}}{2}\bigr)\\
&\qquad \times \Bigl[-(2\,\ct+\sqrt2\,\st)\,v_{42}^{(1)}+(\sqrt2\,\ct-2\,\st)\,v_{43}^{(1)}\Bigr]+\sqrt3\,\epsilon\\
&\qquad \times \big[v_{41}^{(0)}+a_{14}+\frac{F}{2\,f_a}\,(\kappa_u-\kappa_d)\big]\bigg] +(-\st\,v_{42}^{(1)}+\ct\,v_{43}^{(1)})\,\\
&\qquad \times \bigg[m_{\overline\pi}^{2}\Big[(\ct-\sqrt2\,\st)\,v_{42}^{(0)}+(\sqrt2\,\ct+\st)\,v_{43}^{(0)}+a_{24}+\sqrt2\,a_{34}+\frac{\sqrt3\,F}{2\,f_a}\,(\kappa_u+\kappa_d)\Big]\\
&\qquad +\bigl(m_{\overline K}^{2}-\frac{m_{\overline\pi}^{2}}{2}\bigr)\,\Big[-(2\,\ct+\sqrt2\,\st)\,v_{42}^{(0)}+(\sqrt2\,\ct-2\,\st)\,v_{43}^{(0)}-2\,a_{24}+\sqrt2\,a_{34}\\
&\qquad +\frac{\sqrt3\,F}{f_a}\,\kappa_s\Big]\bigg]\Bigg\}\,.
\tag{\theequation}\label{eq:nlo-delta-maa}
\end{align*}

\refstepcounter{equation}
\begin{align*}
\delta\mathcal M_{\overline \pi\, \overline a}={}&\frac{16\,L_8\,m_{\overline\pi}^{4}}{F^2}\,\bigg[v_{41}^{(0)}+a_{14}+\frac{F}{2\,f_a}\,(\kappa_u-\kappa_d)\bigg] +\frac{16\,L_8}{3F^2}\Bigg\{3\,m_{\overline\pi}^{4}\,v_{41}^{(1)}\\*
&\qquad +2\,\sqrt3\,m_{\overline\pi}^{2}\,\epsilon\,\bigg[(\ct-\sqrt2\,\st)\,v_{42}^{(0)}+(\sqrt2\,\ct+\st)\,v_{43}^{(0)}+a_{24}+\sqrt2\,a_{34}\\*
&\qquad +\frac{\sqrt3\,F}{2\,f_a}\,(\kappa_u+\kappa_d)\bigg] -m_{\overline\pi}^{4}\,\Bigl[(\ct-\sqrt2\,\st)\,v_{12}+(\sqrt2\,\ct+\st)\,v_{13}\Bigr]\\
&\qquad \times \bigg[(\ct-\sqrt2\,\st)\,v_{42}^{(0)}+(\sqrt2\,\ct+\st)\,v_{43}^{(0)}+a_{24}+\sqrt2\,a_{34}+\frac{\sqrt3\,F}{2\,f_a}\,(\kappa_u+\kappa_d)\bigg]\\
&\qquad +2\,\bigl(m_{\overline K}^{2}-\frac{m_{\overline\pi}^{2}}{2}\bigr)^2\,\Bigl[(2\,\ct+\sqrt2\,\st)\,v_{12}-(\sqrt2\,\ct-2\,\st)\,v_{13}\Bigr]\\
&\qquad \times \bigg[-(2\,\ct+\sqrt2\,\st)\,v_{42}^{(0)}+(\sqrt2\,\ct-2\,\st)\,v_{43}^{(0)}-2\,a_{24}+\sqrt2\,a_{34}+\frac{\sqrt3\,F}{f_a}\,\kappa_s\bigg]\Bigg\}\\
&+\frac{\sqrt2\,\Lambda_2}{3}\Bigg\{(\st\,v_{12}-\ct\,v_{13})\,\bigg[m_{\overline\pi}^{2}\,\Big[(\ct-\sqrt2\,\st)\,v_{42}^{(0)}+(\sqrt2\,\ct+\st)\,v_{43}^{(0)}+a_{24}+\sqrt2\,a_{34}\\
&\qquad +\frac{\sqrt3\,F}{2\,f_a}\,(\kappa_u+\kappa_d)\Big]+\bigl(m_{\overline K}^{2}-\frac{m_{\overline\pi}^{2}}{2}\bigr)\\
&\qquad \times \Big[-(2\,\ct+\sqrt2\,\st)\,v_{42}^{(0)}+(\sqrt2\,\ct-2\,\st)\,v_{43}^{(0)}-2\,a_{24}+\sqrt2\,a_{34}+\frac{\sqrt3\,F}{f_a}\,\kappa_s\Big]\bigg]\\
&\qquad +\bigg[a_{34}-\st\,v_{42}^{(0)}+\ct\,v_{43}^{(0)}-\frac{F}{\sqrt6\,f_a}\,(1-\kappa_u-\kappa_d-\kappa_s)\bigg]\\
&\qquad \times \bigg[-m_{\overline\pi}^{2}\,\Bigl[(\ct-\sqrt2\,\st)\,v_{12}+(\sqrt2\,\ct+\st)\,v_{13}\Bigr]+\bigl(m_{\overline K}^{2}-\frac{m_{\overline\pi}^{2}}{2}\bigr)\\
&\qquad \times \Big[(2\,\ct+\sqrt2\,\st)\,v_{12}-(\sqrt2\,\ct-2\,\st)\,v_{13}\Big]+\sqrt3\,\epsilon\bigg]\Bigg\}\,.
\tag{\theequation}\label{eq:nlo-delta-mpia}
\end{align*}

\refstepcounter{equation}
\begin{align*}
\delta\mathcal M_{\overline \eta\, \overline a}={}&\frac{16\,L_8}{3F^2}\Bigg\{m_{\overline\pi}^{4}\,(\ct-\sqrt2\,\st)\,\bigg[(\ct-\sqrt2\,\st)\,v_{42}^{(0)}+(\sqrt2\,\ct+\st)\,v_{43}^{(0)}+a_{24}+\sqrt2\,a_{34}\\*
&\qquad +\frac{\sqrt3\,F}{2\,f_a}\,(\kappa_u+\kappa_d)\bigg] -2\,\bigl(m_{\overline K}^{2}-\frac{m_{\overline\pi}^{2}}{2}\bigr)^2\,(2\,\ct+\sqrt2\,\st)\\*
&\qquad \times \bigg[-(2\,\ct+\sqrt2\,\st)\,v_{42}^{(0)}+(\sqrt2\,\ct-2\,\st)\,v_{43}^{(0)}-2\,a_{24}+\sqrt2\,a_{34}+\frac{\sqrt3\,F}{f_a}\,\kappa_s\bigg]\Bigg\}\\
&+\frac{\sqrt2\,\Lambda_2}{3}\Bigg\{-\st\,\bigg[m_{\overline\pi}^{2}\,\Big[(\ct-\sqrt2\,\st)\,v_{42}^{(0)}+(\sqrt2\,\ct+\st)\,v_{43}^{(0)}+a_{24}+\sqrt2\,a_{34}\\
&\qquad +\frac{\sqrt3\,F}{2\,f_a}\,(\kappa_u+\kappa_d)\Big]\\
&\qquad +\bigl(m_{\overline K}^{2}-\frac{m_{\overline\pi}^{2}}{2}\bigr)\,\big[-(2\,\ct+\sqrt2\,\st)\,v_{42}^{(0)}+(\sqrt2\,\ct-2\,\st)\,v_{43}^{(0)}-2\,a_{24}+\sqrt2\,a_{34}\\
&\qquad +\frac{\sqrt3\,F}{f_a}\,\kappa_s\big]\bigg] +\bigg[m_{\overline\pi}^{2}\,(\ct-\sqrt2\,\st)-\bigl(m_{\overline K}^{2}-\frac{m_{\overline\pi}^{2}}{2}\bigr)\,(2\,\ct+\sqrt2\,\st)\bigg]\\
&\qquad \times \bigg[a_{34}-\st\,v_{42}^{(0)}+\ct\,v_{43}^{(0)}-\frac{F}{\sqrt6\,f_a}\,(1-\kappa_u-\kappa_d-\kappa_s)\bigg]\Bigg\}\\
&+\frac{16\,L_8}{3F^2}\Bigg\{m_{\overline\pi}^{4}\,(\ct-\sqrt2\,\st)\,\Bigl[(\ct-\sqrt2\,\st)\,v_{42}^{(1)}+(\sqrt2\,\ct+\st)\,v_{43}^{(1)}\Bigr]\\
&\qquad -2\,\bigl(m_{\overline K}^{2}-\frac{m_{\overline\pi}^{2}}{2}\bigr)^2\,(2\,\ct+\sqrt2\,\st) \,\Bigl[-(2\,\ct+\sqrt2\,\st)\,v_{42}^{(1)}+(\sqrt2\,\ct-2\,\st)\,v_{43}^{(1)}\Bigr]\\
&\qquad +\Bigl[3\,m_{\overline\pi}^{4}\,v_{12}+2\,\sqrt3\,m_{\overline\pi}^{2}\,\epsilon\,(\ct-\sqrt2\,\st)\Bigr]\times \bigg[v_{41}^{(0)}+a_{14}+\frac{F}{2\,f_a}\,(\kappa_u-\kappa_d)\bigg]\Bigg\}\\
&+\frac{\sqrt2\,\Lambda_2}{3}\Bigg\{-\st\,\bigg[m_{\overline\pi}^{2}\,\Bigl[(\ct-\sqrt2\,\st)\,v_{42}^{(1)}+(\sqrt2\,\ct+\st)\,v_{43}^{(1)}\Bigr]+\bigl(m_{\overline K}^{2}-\frac{m_{\overline\pi}^{2}}{2}\bigr)\\
&\qquad \times \Bigl[-(2\,\ct+\sqrt2\,\st)\,v_{42}^{(1)}+(\sqrt2\,\ct-2\,\st)\,v_{43}^{(1)}\Bigr]+\sqrt3\,\epsilon\\
&\qquad \times \big[v_{41}^{(0)}+a_{14}+\frac{F}{2\,f_a}\,(\kappa_u-\kappa_d)\big]\bigg]\\
&\qquad +\bigg[m_{\overline\pi}^{2}\,(\ct-\sqrt2\,\st)-\bigl(m_{\overline K}^{2}-\frac{m_{\overline\pi}^{2}}{2}\bigr)\,(2\,\ct+\sqrt2\,\st)\bigg] \,(-\st\,v_{42}^{(1)}+\ct\,v_{43}^{(1)})\Bigg\}\,.
\tag{\theequation}\label{eq:nlo-delta-meta}
\end{align*}

\refstepcounter{equation}
\begin{align*}
\delta\mathcal M_{\overline \eta' \overline a}={}&\frac{16\,L_8}{3F^2}\Bigg\{m_{\overline\pi}^{4}\,(\sqrt2\,\ct+\st)\,\bigg[(\ct-\sqrt2\,\st)\,v_{42}^{(0)}+(\sqrt2\,\ct+\st)\,v_{43}^{(0)}+a_{24}+\sqrt2\,a_{34}\\*
&\qquad +\frac{\sqrt3\,F}{2\,f_a}\,(\kappa_u+\kappa_d)\bigg] +2\,\bigl(m_{\overline K}^{2}-\frac{m_{\overline\pi}^{2}}{2}\bigr)^2\,(\sqrt2\,\ct-2\,\st)\\*
&\qquad \times \bigg[-(2\,\ct+\sqrt2\,\st)\,v_{42}^{(0)}+(\sqrt2\,\ct-2\,\st)\,v_{43}^{(0)}-2\,a_{24}+\sqrt2\,a_{34}+\frac{\sqrt3\,F}{f_a}\,\kappa_s\bigg]\Bigg\}\\
&+\frac{\sqrt2\,\Lambda_2}{3}\Bigg\{\ct\,\Bigg[m_{\overline\pi}^{2}\,\Big[(\ct-\sqrt2\,\st)\,v_{42}^{(0)}+(\sqrt2\,\ct+\st)\,v_{43}^{(0)}+a_{24}+\sqrt2\,a_{34}\\
&\qquad +\frac{\sqrt3\,F}{2\,f_a}\,(\kappa_u+\kappa_d)\Big]\\
&\qquad +\bigl(m_{\overline K}^{2}-\frac{m_{\overline\pi}^{2}}{2}\bigr)\,\bigg[-(2\,\ct+\sqrt2\,\st)\,v_{42}^{(0)}+(\sqrt2\,\ct-2\,\st)\,v_{43}^{(0)}-2\,a_{24}+\sqrt2\,a_{34}\\
&\qquad +\frac{\sqrt3\,F}{f_a}\,\kappa_s\bigg]\Bigg] +\bigg[m_{\overline\pi}^{2}\,(\sqrt2\,\ct+\st)+\bigl(m_{\overline K}^{2}-\frac{m_{\overline\pi}^{2}}{2}\bigr)\,(\sqrt2\,\ct-2\,\st)\bigg]\\
&\qquad \times \bigg[a_{34}-\st\,v_{42}^{(0)}+\ct\,v_{43}^{(0)}-\frac{F}{\sqrt6\,f_a}\,(1-\kappa_u-\kappa_d-\kappa_s)\bigg]\Bigg\}\\
&+\frac{16\,L_8}{3F^2}\Bigg\{m_{\overline\pi}^{4}\,(\sqrt2\,\ct+\st)\,\Bigl[(\ct-\sqrt2\,\st)\,v_{42}^{(1)}+(\sqrt2\,\ct+\st)\,v_{43}^{(1)}\Bigr]\\
&\qquad +2\,\bigl(m_{\overline K}^{2}-\frac{m_{\overline\pi}^{2}}{2}\bigr)^2\,(\sqrt2\,\ct-2\,\st) \,\Bigl[-(2\,\ct+\sqrt2\,\st)\,v_{42}^{(1)}+(\sqrt2\,\ct-2\,\st)\,v_{43}^{(1)}\Bigr]\\
&\qquad +\Bigl[3\,m_{\overline\pi}^{4}\,v_{13}+2\,\sqrt3\,m_{\overline\pi}^{2}\,\epsilon\,(\sqrt2\,\ct+\st)\Bigr]\times\bigg[v_{41}^{(0)}+a_{14}+\frac{F}{2\,f_a}\,(\kappa_u-\kappa_d)\bigg]\Bigg\}\\
&+\frac{\sqrt2\,\Lambda_2}{3}\Bigg\{\ct\,\bigg[m_{\overline\pi}^{2}\,\Big[(\ct-\sqrt2\,\st)\,v_{42}^{(1)}+(\sqrt2\,\ct+\st)\,v_{43}^{(1)}\Big]+\bigl(m_{\overline K}^{2}-\frac{m_{\overline\pi}^{2}}{2}\bigr)\\
&\qquad \times \Bigl[-(2\,\ct+\sqrt2\,\st)\,v_{42}^{(1)}+(\sqrt2\,\ct-2\,\st)\,v_{43}^{(1)}\Bigr]+\sqrt3\,\epsilon\\
&\qquad \times \big[v_{41}^{(0)}+a_{14}+\frac{F}{2\,f_a}\,(\kappa_u-\kappa_d)\big]\bigg]\\
&\qquad +\bigg[m_{\overline\pi}^{2}\,(\sqrt2\,\ct+\st)+\bigl(m_{\overline K}^{2}-\frac{m_{\overline\pi}^{2}}{2}\bigr)\,(\sqrt2\,\ct-2\,\st)\bigg] \,(-\st\,v_{42}^{(1)}+\ct\,v_{43}^{(1)})\Bigg\}\,.
\tag{\theequation}\label{eq:nlo-delta-metpa}
\end{align*}

\endgroup

\bibliographystyle{apsrev4-1}
\bibliography{ALPgg}
\end{document}